\documentclass[11pt,a4paper]{article}
\usepackage[margin=27mm,top=27mm,bottom=28mm]{geometry}
\usepackage[T1]{fontenc}
\usepackage{lmodern,microtype,amsmath,amssymb,amsthm,booktabs,tabularx}
\usepackage{xcolor}
\definecolor{ink}{RGB}{24,56,105}
\usepackage[colorlinks=true,linkcolor=ink,citecolor=ink,urlcolor=ink,bookmarksnumbered=true]{hyperref}
\hypersetup{pdftitle={A Phase Transition from Subexponential to Near-Exhaustive Time in SAT},pdfauthor={Junran Wu and Ke Xu}}
\newtheorem{theorem}{Theorem}[section]
\newtheorem{lemma}[theorem]{Lemma}
\newtheorem{corollary}[theorem]{Corollary}
\newtheorem{proposition}[theorem]{Proposition}
\theoremstyle{definition}
\newtheorem{definition}[theorem]{Definition}
\newtheorem{assumption}[theorem]{Assumption}
\newtheorem{example}[theorem]{Example}

\newcommand{\rate}{\gamma}
\newcommand{\poly}{\operatorname{poly}}
\newcommand{\E}{\mathbb E}
\newcommand{\PP}{\mathcal P}
\newcommand{\FF}{\mathcal F}
\newcommand{\ceil}[1]{\left\lceil #1\right\rceil}
\newcommand{\floor}[1]{\left\lfloor #1\right\rfloor}
\newcommand{\arx}[1]{\href{https://arxiv.org/abs/#1}{arXiv:#1}}
\newcommand{\doi}[1]{\href{https://doi.org/#1}{doi:\detokenize{#1}}}
\numberwithin{equation}{section}
\hypersetup{bookmarksdepth=2}
\title{\bfseries A Phase Transition from Subexponential\\[3pt] to Near-Exhaustive Time in SAT}
\author{Junran Wu and Ke Xu\\[5pt]
  \normalsize State Key Laboratory of Complex \& Critical Software Environment, Beihang University\\[2pt]
  \normalsize\texttt{\{wu\_junran, kexu\}@buaa.edu.cn}}
\date{}
\begin{document}
\maketitle
\vspace{-2em}
\begin{abstract}
\normalsize

When does SAT begin to require nearly exhaustive search? Typical SRK-ESH posits near-exhaustive worst-case hardness for self-referential $K$-SAT with typical variable supports. For fixed $d,D>0$, consider formulas on $n$ variables with width at most $\ceil{d\log n}$ and at most $Dn^{1+b}$ clauses. At $b=0$ a deterministic subexponential algorithm exists. Under Typical SRK-ESH the optimal exponential rate jumps to one for every fixed $b>0$, even with at most one solution. The number of clauses supported inside a variable set helps explain the limits of direct pruning on random instances and controls the transfer of hardness to lower densities on every promised input.

Typical SRK-ESH provides a common foundation for hardness hypotheses across classical, parameterized and fine-grained complexity, including Weak ETH, the Satisfiability Hypothesis, pw-SETH and tw-SETH. Under Typical SRK-ESH, 3SAT and Unique-3SAT have power index one despite exponential rate zero. In primal pathwidth $w$, their rate jumps from zero to one as the variable bound grows from $Dw$ to $Dw^{1+b}$ for $D>1$ and fixed $b>0$. Unconditionally, we resolve Lampis's open question by proving that pw-SETH is equivalent to its three-occurrence version.

For Set Cover and Unique Set Cover with $s$ sets, budget $k=\floor{ps}$ and fixed $0<p<1$, increasing the universe bound from $Ds$ to $Ds^{1+b}$ gives the same conditional transition relative to the $\binom{s}{k}$ candidates. The rate in $s$ rises from zero to $H_2(p)$. Both results extend to unweighted Steiner Tree. For Orthogonal Vectors and Unique-OV, the critical power of $\log q$ is exactly one. Under Typical SRK-ESH, raising the dimension bound from $D\log q$ to $D(\log q)^{1+b}$ for any fixed $D,b>0$ changes the optimal exponent in list size $q$ from strictly below two to two. This implies the deterministic moderate-dimensional Orthogonal Vectors hypothesis. These transitions suggest a common structural origin for hardness at different scales.

\end{abstract}

\begingroup
\par
\endgroup

\clearpage
\begingroup
\small
\setcounter{tocdepth}{2}
\makeatletter
\renewcommand*\l@section[2]{\addvspace{1pt}\@dottedtocline{1}{0pt}{1.8em}{\bfseries #1}{\bfseries #2}}
\makeatother
\tableofcontents
\endgroup
\clearpage
\section{Introduction}
\label{sec:intro}

Computational complexity classifies problems by the resources needed to solve them. Two fundamental questions are \emph{why a problem is hard} and \emph{how hard it is}. Taking the hardest problems as benchmarks, we can approach these questions through three tasks. \emph{Identify the limit} by determining when a natural upper bound is optimal. \emph{Explain the limit} by investigating the structural origin of hardness. \emph{Use the limit} to measure the difficulty of other problems through reductions that preserve the relevant scale.

\begingroup\interlinepenalty=10000
For many combinatorial problems, exhaustive search provides a natural upper bound. Xu and Zhou~\cite{XZ} argued that exhaustive search is a more fundamental concept than polynomial-time computation. They referred to the necessity of exhaustive search as \emph{extreme hardness} and proposed studying it through self-referential instances. For SAT on $n$ variables, extreme hardness means that no uniform deterministic algorithm can save a fixed fraction of the exponent in the $2^n$ exhaustive-search bound.\par
\endgroup

A reduction can transfer a lower bound without explaining the structural origin of hardness. We ask whether the structure that helps explain the hardness of a source problem can also guide its quantitative transfer to other problems. \emph{Can computational hardness at different scales have a common structural origin?}

Recent work on self-referential $K$-SAT offers a starting point. Fang et al.~\cite{FLL} proposed a family of candidates for extreme hardness and formulated the self-referential $K$-SAT exhaustive-search hypothesis (SRK-ESH), supported by their analysis of solution independence and proof complexity. Luo and Xu~\cite{LX} introduced \emph{relative incompleteness}, generalizing G\"odelian incompleteness. In SAT, two formulas can agree on every observed clause yet differ in satisfiability. Fu, Liu and Xu~\cite{FLX} preserved both this self-referential obstruction and the optimal exponential rate in encodings into six other problems.

The fixed-width algorithm of OpenAI~\cite{OAI} sharpens the question of where extreme hardness begins. For every fixed $k$, it deterministically counts the satisfying assignments of a $k$-CNF on $n$ variables and $M$ clauses in time $(n+M)^{O_k(1)}2^{o(n)}$. \emph{If SAT can be solved in subexponential time at every fixed clause width, where does exponential hardness first arise, and when does the running time become nearly exhaustive?}

Both width and density matter. With $M=O(n)$ clauses, SAT admits a deterministic subexponential algorithm even at arbitrary width~\cite{CMZ}. At width $\ceil{(1+\varepsilon)\log n}$ and $M=\Theta(n^{2+\varepsilon})$ clauses for fixed $\varepsilon>0$, SRK-ESH predicts near-exhaustive hardness. For general CNF, Dantsin and Wolpert~\cite{DW} obtained the deterministic time bound $O^*\!\left(2^{n(1-1/\log(2M))}\right)$. At the self-referential clause count, this gives a superpolynomial speedup while saving a vanishing fraction of the exponent. This observation led Fu, Liu and Xu~\cite[Section 8.2]{FLX} to ask whether natural bounds on width and density yield an optimal exponential rate strictly between zero and one.

We fix the width bound at $\ceil{d\log n}$ and vary the clause budget $Dn^{1+b}$. Typical SRK-ESH restricts SRK-ESH to formulas whose variable supports satisfy a uniform bound on the number of clauses internal to each variable set. Under this hypothesis, the optimal exponential rate jumps from zero at $b=0$ to one for every fixed $b>0$. One fixed source family gives the transition for all $d,D>0$, even for target formulas with at most one solution.

The same structural property that helps explain the limits of direct pruning on random instances also guides a deterministic reduction on every promised input. This connection raises a broader question. Could extreme hardness provide a starting point for understanding computational hardness in general? Section~\ref{sec:discussion} discusses why the most revealing instances of computational hardness may be found where hardness is most extreme, and how a hypothesis capturing a common source of hardness might help us understand why many problems are hard and determine how hard they are.

\subsection{Width, density and the exponential rate}

For a family on $n$ variables, the rate is the infimum of the constants $c$ for which a uniform deterministic algorithm runs in time $O^*(2^{cn})$. Here $O^*$ suppresses a polynomial in the input length, and all logarithms are binary unless indicated otherwise. Extreme hardness thus means rate one, allowing savings of $o(n)$ in the exponent.

The density transition concerns worst-case running time, whereas the satisfiability threshold concerns the probability that a random formula has a solution. For $M$ independent uniform clauses of width $K$, the expected number of solutions is
\[
  2^n(1-2^{-K})^M.
\]
If this expectation tends to a positive constant, halving the clause count raises it to $2^{n/2+o(n)}$. At logarithmic width, Typical SRK-ESH implies that the corresponding CNF families have worst-case exponential rate one under both clause budgets.

Fang et al.~\cite{FLL} studied this constant-expectation window at $K=\ceil{a\log n}$, $a>1$. In a formula with a unique solution, they replace one redundant clause by a clause on the same variables that excludes the solution. The resulting unsatisfiable companion shares all its variable supports with the original mother. We therefore bound the number of clauses supported entirely inside each variable set, a condition preserved by every legal replacement.

\subsection{Main results and proof ideas}

Section~\ref{sec:pre} gives unconditional evidence for rate one in two search models. With high probability over a random mother with typical supports, ordered search with direct conflict checks requires at least $2^{N-o(N)}$ nodes on every legal companion. On the mother, direct unit propagation with fair guesses succeeds with probability at most $2^{-N+o(N)}$ on average per trial, even with adaptive variable choices.

Corollary~\ref{co:joint} connects these search bounds to the reduction. With high probability, exponentially many partial assignments survive direct checks at a suitable depth, yet almost all survivors leave formulas within the target clause budget. For the worst-case reduction, Sections~\ref{sec:weights} and~\ref{sec:support} use high moments to bound the fraction of \emph{all} partial assignments exceeding the budget on every promised input. This yields the density transition (Theorem~\ref{th:phase}) and an unconditional inequality relating the source and target rates (Theorem~\ref{th:quant}).

Typical SRK-ESH implies SRK-ESH by inclusion and hence the general CNF-SAT exhaustive-search hypothesis (CNF-ESH)~\cite{FLX}. For each fixed $\eta>0$, choosing $b$ small enough lets us encode the lower-density formulas on $N$ variables as sparse 3CNFs on $O(N^{1+\eta})$ variables without changing the solution count. Section~\ref{sec:three} obtains power index one for 3SAT and Unique-3SAT, yielding Weak ETH and the Satisfiability Hypothesis (SH) of Stearns and Hunt.

Section~\ref{sec:pw} resolves Lampis's open question~\cite[following Theorem~5, full version]{Lampis} on whether three occurrences per variable permit a smaller exponential base for 3SAT in primal pathwidth. A running count enforces consistency among variable copies with only $O(\log(w+2))$ extra width for any supplied width $w$, preserving solution counts and every fixed exponential base. Under Typical SRK-ESH, the rate in minimum pathwidth jumps from zero to one between variable bounds $Dw$ and $Dw^{1+b}$ for $D>1$ and fixed $b>0$, even for three-occurrence Unique-3SAT with an optimal decomposition supplied.

For Set Cover with $s$ sets and budget $k=\floor{ps}$, the natural search space has $\binom{s}{k}$ candidates. Section~\ref{sec:cover} proves the same transition relative to this space as the universe bound grows from $Ds$ to $Ds^{1+b}$. For fixed $0<p<1$, the rate in $s$ jumps from zero to the binary entropy $H_2(p)$. The results extend to Unique Set Cover and unweighted Steiner Tree.

In the reduction to Orthogonal Vectors (OV), each clause contributes one coordinate. Section~\ref{sec:ov} thus translates the density transition for SAT into a dimension transition for OV and Unique-OV. For every fixed $D>0$, the optimal exponent in list size $q$ is strictly below two at dimension bound $D\log q$. Under Typical SRK-ESH it reaches two at $D(\log q)^{1+b}$ for every fixed $b>0$. The deterministic moderate-dimensional Orthogonal Vectors hypothesis (MD-OVH) follows as Corollary~\ref{co:mdovh}.

\subsection{Relation to earlier work}

Karp~\cite{Karp} used polynomial-time reductions from satisfiability and other complete problems to classify combinatorial problems by their relation to polynomial-time solvability. The choice of what a reduction must preserve becomes decisive when comparing exponential rates. For example, doubling the number of variables in a SAT reduction can erase the benefit of a $2^{0.9n}$-time target algorithm. Fine-grained complexity addresses this issue by asking whether a speedup for the target would give a speedup for a benchmark problem, with the cost of all calls included~\cite{VW}.

Cygan et al.~\cite{Cygan} studied the optimal exponential growth rates of several problems with natural exhaustive searches. They proved equivalent formulations of SETH for CNF-SAT, Hitting Set, Set Splitting and NAE-SAT, among others. In their bounded-width formulation, the clause width $k$ may depend on the desired saving $\delta$. Typical SRK-ESH fixes the source family independently of both the desired saving and the target density exponent.

Fu, Liu and Xu~\cite{FLX} preserve the self-referential obstruction and the optimal exponential rate in six canonical encodings. They keep the target parameter within $o(N)$ of the source variable count $N$. Here a bound on internal clause counts lets us transfer a fixed saving even when each residual formula retains only a constant fraction of the variables. For Set Cover we vary the weight in the block encodings of~\cite{Cygan,FLX} with the budget. The freedom to choose the SAT width coefficient then lets us meet arbitrarily small positive bounds on the density exponent and the logarithmic frequency coefficient.

Impagliazzo and Paturi~\cite{IP} studied how the SAT exponent depends on clause width. The sparsification lemma of Impagliazzo, Paturi and Zane~\cite{IPZ} reduces fixed-width SAT to a disjunction of sparse instances. Calabro, Impagliazzo and Paturi~\cite{CIP} related limiting rates for fixed width and fixed density. Chen, Mao and Zhang~\cite[Appendix A]{CMZ} studied growing widths and linear clause counts. Our reduction works at logarithmic width and reaches every fixed positive density exponent from one high-density source.

Stearns and Hunt~\cite{SH} introduced the power index. The MIT Hardness Group~\cite{MIT} proved the equivalence of SH and Weak ETH and studied reductions from 3SAT. We reverse the direction, deriving the lower bound for sparse 3SAT from a logarithmic-width promise.

Lampis~\cite{Lampis} introduced pw-SETH to study the optimality of dynamic programming on path decompositions. Lampis and Vasilakis~\cite{LV} proposed pw-ETH, which rules out subexponential dependence on primal pathwidth. We derive both hypotheses and determine how the ratio of the number of variables to pathwidth affects the optimal rate.

Abboud et al.~\cite{ABDN} studied the consequences of a strongly subquadratic OV algorithm with polynomial dependence on dimension. Under SRK-ESH, Zhou~\cite{Zhou} excluded such a saving for lists of size $q$ at dimension bound $C_0(1+\log q)^{2+\varepsilon}$. Under the stronger Typical SRK-ESH, we lower this bound to $D(\log q)^{1+b}$ for every fixed $D,b>0$, approaching the logarithmic dimension where Chan and Williams~\cite{CW} give a deterministic strongly subquadratic algorithm.

\section{Typical SRK-ESH}
\label{sec:pre}

We restrict the supports of self-referential formulas and examine the evidence that the resulting family retains exponential rate one.

\subsection{Self-referential \texorpdfstring{$K$}{K}-SAT and exponential rates}

A formula on $[N]=\{1,\ldots,N\}$ is an indexed list of clauses. We discard tautologies and duplicate literals within clauses, retaining repeated clause positions. An empty clause certifies unsatisfiability. Clause $i$ has variable set (support) $S_i$, and the width is $\max_i|S_i|$.

Write $\FF(K,M)$ for the family with width at most $K(N)$ and at most $M(N)$ clauses. Algorithms on a promise family $\mathcal D$ need to be correct and obey the time bound on that family. We write
\[
 \rate(\mathcal D)=\inf\{c\geq0:\text{a uniform deterministic algorithm decides $\mathcal D$
 in time }O^*(2^{cN})\}.
\]
Throughout, time bounds and hardness hypotheses use a common uniform deterministic random-access model. For input length $B$ and running time $T$, words have $O(\log(B+T+2))$ bits and each word operation costs at most polynomial time in the word length. SAT inputs explicitly declare all variables, including unused ones, so $N\le B$. Finitely many small cases can be solved exhaustively. Rate one excludes every \emph{fixed saving} $O^*(2^{(1-\delta)N})$, $\delta>0$. Rate zero allows a different algorithm for each positive exponent. Lemma~\ref{le:linear} gives a single subexponential algorithm at bounded density.

Fix $a>1$ and $\lambda_0>0$. The parameters in~\cite[Section 7.2]{FLL} and~\cite[Section 2]{FLX} are
\begin{equation}\label{eq:srk}
 K_N=\ceil{a\log N},\qquad
 M_N=\floor{\frac{N\ln 2-\ln\lambda_0}{-\ln(1-2^{-K_N})}}
      =\Theta(N^{1+a}).
\end{equation}
A mother formula $F$ has a unique solution $s$. Deleting a clause at a legal (redundant) index $j$ leaves $s$ unique. Replacing it by the clause on $S_j$ falsified by $s$ gives an unsatisfiable companion $F^{(j)}$. The promise $\PP$ consists of the mothers and companions of~\cite{FLL}. The algorithm receives only the formula.

In the random model each clause independently chooses a uniform $K_N$-subset of $[N]$ and a uniform forbidden pattern. The mother and companion share $G=(S_i)_{i=1}^{M_N}$ and hence all counts $e_G(U)=|\{i:S_i\subseteq U\}|$. The original SRK-ESH~\cite[Assumption 1]{FLL} asserts $\gamma(\PP)=1$. Does this rate persist under a restriction on $G$?

\subsection{Typical supports and preservation of self-reference}

Only clauses internal to $U$ can be falsified by assigning $U$. We call $G$ typical, written $G\in\mathcal G_N$, if
\begin{equation}\label{eq:typ}
 e_G(U)\leq 4\left(N+M_N\frac{\binom{|U|}{K_N}}{\binom{N}{K_N}}\right)
 \qquad(U\subseteq[N]).
\end{equation}
The second summand is $\E e_G(U)$. The additive $N$ allows simultaneous control over all $U$. Set $\PP_{\rm typ}=\{F\in\PP:G(F)\in\mathcal G_N\}$, independent of the target density.

To cover the overlapping pools of Section~\ref{sec:weights}, fix sets $V_i\subseteq[N]$ of size at least $\sigma N$ for fixed $0<\sigma\le1$. Choose each $S_i$ independently and uniformly among the $K$-subsets of $V_i$. Then
\[
 \mu(U)=\E e_G(U)=\sum_{i=1}^M\frac{\binom{|U\cap V_i|}{K}}{\binom{|V_i|}{K}},
\]
using zero when the upper argument of the numerator is smaller than $K$.

\begin{lemma}\label{le:uniform}
With probability at least $1-\exp(-(4-\ln 2)N)$ the supports satisfy
\begin{equation}\label{eq:uniform}
 e_G(U)\leq 4(N+\mu(U))\qquad\text{for every }U\subseteq[N].
\end{equation}
\end{lemma}
\begin{proof}
Independence gives $\E\exp(e_G(U))\leq\exp((e-1)\mu(U))$. Markov's inequality bounds the failure probability for fixed $U$ by $e^{-4N}$. Sum over all $2^N$ sets.
\end{proof}

With $V_i=[N]$ and parameters~\eqref{eq:srk}, \eqref{eq:uniform} gives~\eqref{eq:typ}. Let $X$ count solutions and $W_1$ count assignments violating exactly one clause.

\begin{proposition}\label{pr:evidence}
In the full-pool random model at~\eqref{eq:srk},
\[
 \Pr(G\notin\mathcal G_N\mid X=1)\leq e^{-\Omega(N)}.
\]
Conditional on $X=1$, with probability $1-o(1)$ the support belongs to $\mathcal G_N$ and at least $M_N-N\log N$ indices are redundant. Every legal solution-blocking replacement preserves membership in $\mathcal G_N$.
\end{proposition}
\begin{proof}
By the Poisson limit~\cite{FLL}, $\Pr(X=1)\to\lambda_0e^{-\lambda_0}>0$, so conditioning costs a constant factor in Lemma~\ref{le:uniform}. With $q=2^{-K_N}$, independence gives
$\E W_1=2^NM_Nq(1-q)^{M_N-1}=\E X\cdot M_Nq/(1-q)=O(N)$.
Here $\E X\to\lambda_0$ and $M_Nq=\Theta(N)$. Deleting a nonredundant clause from a mother creates another solution, which violates exactly that clause in the original formula. Distinct indices require distinct witnesses. Markov's inequality gives $\Pr(W_1>N\log N\mid X=1)=O(1/\log N)$. Replacement changes only signs.
\end{proof}

\subsection{Logical and structural foundations of the hardness hypothesis}
\label{sec:evidence}

\paragraph{Solution independence.}
How does clause width affect the dependence between candidate solutions? Let $X$ count the satisfying assignments of a standard random $K$-SAT formula. At the critical scale $\E X=\Theta(1)$, Fang et al.~\cite[Theorem~1]{FLL} showed that for every fixed $K\geq2$, pairs of assignments at small positive relative Hamming distance contribute an exponentially large amount to the normalized second factorial moment
\[
 \frac{\E[X(X-1)]}{(\E X)^2}.
\]
For $K_N=\ceil{a\log N}$ with $a>1$ and the clause count in~\eqref{eq:srk}, this ratio tends to one. In this sense, the events that two distinct assignments satisfy the formula are asymptotically independent on average. Fang et al.~\cite[Theorem~4]{FLL} proved both this limit and the convergence of $X$ to a Poisson law of mean $\lambda_0$. Unsatisfiable and uniquely satisfiable instances thus occur with limiting probabilities $e^{-\lambda_0}$ and $\lambda_0e^{-\lambda_0}$, respectively.

\paragraph{Solution geometry.}
Where is the unique solution located, and how far away are its potential competitors? For any $G$ admitting uniqueness, complementing variables permutes equiprobable signings, preserves uniqueness and acts transitively on assignments. Thus before seeing the signs,
\begin{equation}\label{eq:uniformsolution}
 \Pr(s=x\mid G,\,X=1)=2^{-N}
 \qquad (x\in\{0,1\}^N).
\end{equation}
Even complete knowledge of the variable supports gives no information about the location of the unique solution.

To examine the surrounding solution space, write $M_N(\lambda)$ for the clause count in~\eqref{eq:srk} with parameter $\lambda$. For fixed $t>0$, delete the last $L$ clauses, where
\[
 L=M_N(\lambda_0)-M_N(\lambda_0e^t)=t2^{K_N}+O(1).
\]
The number of solutions of the remaining formula converges to a Poisson law of mean $\lambda=\lambda_0e^t$~\cite[Theorem~4]{FLL}. If this formula has a unique solution, it survives the independent final clauses with probability $(1-2^{-K_N})^L\to e^{-t}$. Given $X=1$, the remaining formula has at least one solution. By Proposition~\ref{pr:evidence}, conditioning also on $G\in\mathcal G_N$ changes the probability of exactly one remaining solution by $o(1)$. Its limit is therefore $\lambda e^{-\lambda}e^{-t}/(\lambda_0e^{-\lambda_0})$. Hence
\[
 \Pr(\text{at least two solutions after deletion}\mid X=1,\,G\in\mathcal G_N)
 \ \longrightarrow\ 1-\exp\{-\lambda_0(e^t-1)\}.
\]

By Zhao~\cite[Theorem IV.3]{Zhao}, with high probability every distinct pair of solutions after deletion has Hamming distance $(1/2+o(1))N$. This persists under the positive-probability conditioning above. Removing a prescribed $O(1/N)$ fraction of clauses can thus restore solutions at distance nearly $N/2$ from $s$.

\paragraph{Relative incompleteness.}
Luo and Xu~\cite{LX} introduced \emph{relative incompleteness} as a generalization of G\"odelian incompleteness. Their framework asks whether a common background admits two realizations giving opposite answers to the same question. In arithmetic, an independent sentence and its negation hold in different models of the same theory. In SAT, the common background consists of the observed clauses. Two completions may agree on all of them and differ in satisfiability. In self-referential $K$-SAT, replacing a single unobserved clause at a legal position can eliminate the unique solution while preserving all variable supports~\cite[Theorem~6]{FLL}.

For satisfiable $F$, delete clause $j$ to obtain $Q_j$ and let $B_{t,S_j}$ forbid pattern $t$ on $S_j$. Their projection criterion is
\begin{equation}\label{eq:projection}
 Q_j\land B_{t,S_j}\text{ is unsatisfiable}
 \quad\Longleftrightarrow\quad
 \{x|_{S_j}:x\models Q_j\}=\{t\}.
\end{equation}
Indeed, $Q_j$ has a solution and the new clause eliminates exactly those projecting to $t$. At a legal index of a mother, the only blocking pattern is therefore $s|_{S_j}$.

In the clause-query model, the evaluator knows the parameters and learns the formula only by querying indexed clauses. On a typical mother $F$ with $r$ legal positions, fewer than $r$ queries miss some legal $j$. Both $F$ and $F^{(j)}$ are promised and give the same record, even for adaptive deterministic queries since identical replies force identical next queries. Select the companion on acceptance and the mother otherwise~\cite{LX}. The selected formula is satisfiable exactly when the evaluator does not accept. Acceptance would select an unsatisfiable formula and rejection a satisfiable one. A sound evaluator must leave this record undecided, giving the $r$-query bound~\cite[Theorem 9]{FLL}.

\paragraph{Preservation under reductions.}
The six encodings $R_i$ of Fu, Liu and Xu~\cite[Theorems 7.1 and 7.2, Corollary 7.3]{FLX} preserve this ambiguity on $\PP_{\rm typ}$ for NAE-SAT, Hitting Set, Set Splitting, Set Cover, Hypergraph Independent Set and binary integer feasibility. Each position has its own constraint group, so fewer than $r$ observations miss a legal group. Under their normalizations the encoded solution violates just one companion constraint, whose deletion restores uniqueness. Moreover,
\begin{equation}\label{eq:images}
 \gamma(\PP_{\rm typ})=\gamma(R_i(\PP_{\rm typ})),\qquad 1\leq i\leq6,
\end{equation}

where each rate uses its own parameter. Indeed, both directions on the canonical images cost $2^{o(N)}$ time and the parameters are $N+o(N)$~\cite[Corollary 7.5]{FLX}. Composition with a solver of exponent $c$ costs $2^{cN+o(N)}$ in either direction. Take infima.

\subsection{Unconditional evidence for exponential rate one}
\label{sec:whyone}

Why conjecture rate one? The expansion condition of Fang et al.~\cite[Theorems 13, 14 and 16]{FLL} holds with high probability even given uniqueness and typical supports, an event of positive limiting probability. All legal companions share this expansion and hence the exponential lower bounds on Resolution size and on monomial size for polynomial calculus, polynomial calculus with resolution and sum of squares in the respective encodings.

A bound of $2^{\Omega(N)}$ leaves the coefficient in the exponent open. Reducing $2^N$ to $2^{(1-\delta)N}$ requires a gain of $2^{\delta N}$. Can direct conflicts or unit implications achieve this for fixed $\delta>0$?

\paragraph{Survival of partial assignments.}
For $U\subseteq[N]$, let $Z_F(U)$ count the assignments on $U$ satisfying every clause supported entirely in $U$. A surviving assignment may have no extension to a solution. The distinction is particularly sharp for a companion, for which $Z_F([N])=0$.

\begin{theorem}[Survival of partial assignments]\label{th:survive}
Fix $0<\eta<1$ and choose $c$ such that
\[
 0<c<\tfrac14\min\{1,a,-a\log(1-\eta)\}.
\]
With probability $1-o(1)$ over the supports in~\eqref{eq:srk}, simultaneously for every signing $F$ and every $U$ of size at most $(1-\eta)N$,
\[
 Z_F(U)\geq 2^{|U|-O_{a,c}(N^{1-c}\log N)}.
\]
The error is uniform in $U$ and the signs. The conclusion holds with high probability conditional on a uniquely satisfiable mother with typical supports, simultaneously for all its companions.
\end{theorem}

\begin{proof}
Put $K=K_N$, $M=M_N$, $\beta=c/a$. For Corollary~\ref{cor:ordered} we allow $c,\eta$ to vary subject to the stated inequalities and $c\ge C/\sqrt{\ln N}$ for a sufficiently large $C=C(a)$. Then $N^c$ dominates every polylogarithm. With high probability~\eqref{eq:typ} gives, uniformly in $U$,
$e_G(U)\le4N+4M(1-\eta)^K\le N^{1+a-3c}$
since $(1-\eta)^K\le N^{-4c}$. We claim that with high probability all sets $W$ of size $w\le N^{1-c/2}$ satisfy
\begin{equation}\label{eq:smallsets}
 (1-\beta/2)K e_G(W)\leq |W|.
\end{equation}
For $w<K$ this is automatic. Otherwise put $l=1+\floor{w/((1-\beta/2)K)}$. A union bound over $w$-sets and $l$ clause positions gives failure probability at most
\begin{equation}\label{eq:smalltail}
 \binom Nw\binom Ml(w/N)^{Kl}
 \le \exp\!\left[\left(C_a-\frac{c^2}{4a}\ln N\right)w\right].
\end{equation}
Indeed, the natural logarithm of the left side is at most $w+l\ln M-(Kl-w)\ln(N/w)$. As $l\le3w/K$, $Kl-w\ge\beta w/2$, $\ln(N/w)\ge(c/2)\ln N$ and $M\le N^{a+2}$, take $C_a=1+3(a+2)\ln 2/a$. Choosing $C^2/(4a)>C_a+1$ bounds the sum by $\sum_{w\ge K}e^{-w}=o(1)$, with the sharper bound $\exp(-\Omega_{a,c}((\ln N)^2))$ for fixed $c$.

Fix such supports and an eligible $U$. The set $H_0$ of variables of internal degree above $N^{a-2c}$ has size at most $Ke_G(U)/N^{a-2c}\le KN^{1-c}$. Repeatedly adjoin an internal edge meeting the current set in at least $\beta K$ variables and adding a new one. If the set $H_j$ after $j$ additions first exceeds $B=(2/\beta-1)|H_0|$, then
$|H_j|\le B+K\le(2K/\beta)N^{1-c}+K=o(N^{1-c/2})$
since $K/\beta=O_a((\ln N)^{3/2})$. Applying~\eqref{eq:smallsets} to $H_j$ and counting the $j$ distinct added edges gives
\[
 j(1-\beta/2)K\le |H_j|\le |H_0|+j(1-\beta)K.
\]
Thus $j\le2|H_0|/(\beta K)$ and $|H_j|\le B$, a contradiction.

In the final set $H$, every collection of contained clauses spans at least as many variables by~\eqref{eq:smallsets} applied to their union. Match them to distinct variables by Hall's theorem, set those variables to satisfy their clauses and fix the rest of $H$ arbitrarily. By the stopping rule each surviving internal clause has width at least $(1-\beta)K$. Under independent fair bits on $U\setminus H$, each failure has probability at most $q=N^{-a+c}$ and shares variables with at most $\Delta=KN^{a-2c}$ other clauses by the choice of $H_0$.

Since $q\Delta=KN^{-c}=o(1)$, the Lov\'asz local lemma~\cite[Lemma 5.1.1]{AS} gives
$Z_F(U)\ge2^{|U|-|H|}(1-2q)^{e_G(U)}$.
Indeed, conditional on avoiding any other failures, each failure has probability at most $q(1-2q)^{-\Delta}\le2q$ by induction on the number avoided. Nonneighbors alone leave its probability unchanged, and avoiding the neighbors given the nonneighbors has probability at least $(1-2q)^\Delta$ by the chain rule and induction. Multiplying the conditional success probabilities gives the bound. Since $qe_G(U)\le N^{1-2c}$ and $-\log(1-2q)=O(q)$ uniformly,
\begin{equation}\label{eq:prefixloss}
 |U|-\log Z_F(U)\leq (2/\beta)KN^{1-c}+O(N^{1-2c}).
\end{equation}
This proves the claim for fixed $c$. Both support estimates are independent of signs and persist under the conditioning by Proposition~\ref{pr:evidence}.
\end{proof}

The mother has one solution and each companion has none. Yet on every set of $\floor{(1-\eta)N}$ variables, $2^{(1-\eta)N-o(N)}$ assignments survive. Their fraction may tend to zero, but direct checks reduce the logarithm of the count by only $o(N)$.

An \emph{ordered search tree} for an unsatisfiable formula uses one permutation of the variables, chosen after inspecting the full signed input. Each internal node branches on both values of the next variable in that permutation. Every leaf must falsify an original clause.

\begin{corollary}[Ordered search]\label{cor:ordered}
Conditional on a uniquely satisfiable mother with typical supports, with probability $1-o(1)$ every ordered search tree for every legal companion has at least
\[
 2^{N-O_a(N/\sqrt{\log N})}
\]
nodes.
\end{corollary}

\begin{proof}
Apply the uniform estimate~\eqref{eq:prefixloss} from the proof of Theorem~\ref{th:survive} with $c=C/\sqrt{\ln N}$ and $\eta=5c/a$. For large $N$ these parameters are admissible since $-a\log(1-\eta)\ge 5c/\ln 2>4c$. As $K/\beta=O_a((\ln N)^{3/2})$ and $N^{-c}=\exp(-C\sqrt{\ln N})$, the loss is $o(N/\sqrt{\ln N})$. Take $U$ to be the first $\floor{(1-\eta)N}$ variables in any chosen order. Every assignment counted by $Z_F(U)$ reaches a distinct node at this depth, since a clause falsified earlier would still be false. The estimate holds simultaneously for all orders and companions.
\end{proof}

Even the best order chosen from the full formula leaves $2^{N-o(N)}$ distinct prefixes at a single depth. A full binary search tree has fewer than $2^{N+1}$ nodes, so the minimum ordered tree size has exponential rate exactly one. The count relies on a common variable set at that depth and separate nodes for distinct prefixes.

\paragraph{Forced variables on the solution path.}
Follow the unique solution $s$ of $F$ in order $\rho$. A step is forced if an input clause restricted by earlier assignments is unit on the current variable. Let $D(F)$ be the maximum number of forced steps over all orders.

A trial starts from the empty assignment and assigns variables without revision, using only such unit implications or fresh fair guesses. Variable choices may depend on $F$ and the full history. At guess $t$, let $\mathcal H_t$ include $F$, all previous trials, all decisions and randomness so far, and the variable just selected. On reaching this guess, its value satisfies $\Pr(B_t=b\mid\mathcal H_t)=1/2$ for $b=0,1$. Success requires producing $s$.

\begin{proposition}[Unit propagation on a mother]\label{pr:force}
Put $K=K_N$, $m=\ceil{8N\ln K/K}$ and $\mathcal E=\{X=1,\,G\in\mathcal G_N\}$. Then
\begin{equation}\label{eq:forcedmoment}
 \Pr(D(F)>2m\mid\mathcal E)\le \exp(-\Omega(m\ln K)),
 \qquad
 \E[2^{D(F)}\mid\mathcal E]\le 2^{2m+O(1)}.
\end{equation}
For each fixed mother the success probability of one trial is at most $2^{-N+D(F)}$. Averaging over the conditional formula distribution and the algorithm's randomness gives
\[
 \Pr(\text{success in one trial}\mid\mathcal E)
 \le 2^{-N+O(N\log\log N/\log N)}.
\]
For every fixed $0<\delta<1$, the probability of any success in at most $2^{(1-\delta)N}$ trials on the same random mother is at most $2^{-\delta N+o(N)}$ conditional on $\mathcal E$, even if the strategy changes with the history.
\end{proposition}

\begin{proof}
Let $B_x(U)$ count clauses internal to $U$ with exactly one true literal under $x$, and put $B(x)=\max_{|U|=N-m}B_x(U)$. In any order along $s$, each forced step among the first $N-m$ variables $U$ has a witness counted by $B_s(U)$, since all other literals were already false. Its unique true literal identifies the step. Adding the last $m$ steps gives $D(F)\le m+B(s)$.

Conditional only on $x\models F$, clauses remain independent with uniform supports and uniform signs among the $2^K-1$ allowed patterns. For $|U|=N-m$, the mean of $B_x(U)$ is at most $\mu=M_N(1-m/N)^K K/(2^K-1)=O(NK^{-7})$. A union bound over $U$ and $j\ge m$ clause positions gives
\[
 \Pr(B(x)\ge j\mid x\models F)
 \le \binom Nm(e\mu/j)^j
 \le \left(\frac{e^2N\mu}{mj}\right)^j
 \le K^{-4j}
\]
since $N\mu/m^2=O(K^{-5}/(\ln K)^2)$. Summing with weights $\Pr(x\models F)$ yields
$\Pr(B(s)\ge j\mid\mathcal E)\le(\E X/\Pr(\mathcal E))K^{-4j}\le C_0K^{-4j}$
with $C_0$ uniform by Proposition~\ref{pr:evidence}. Taking $j=m$ proves the first bound in~\eqref{eq:forcedmoment}. Summing the full tail gives
\[
 \E[2^{D(F)}\mid\mathcal E]
 \le 2^m\left(2^m+C_0\sum_{j=m}^{\infty}(2K^{-4})^j\right)
 \le 2^{2m+O(1)}.
\]

Fix $F$ and the history before a trial. Let $A_t$ mean that the first $t$ guesses occur and are correct, with $A_0$ certain. Conditional fairness gives
$\Pr(A_t)=\tfrac12\Pr(A_{t-1}\cap\{\text{guess }t\text{ is reached}\})\le\tfrac12\Pr(A_{t-1})$.
Success follows $s$ in some order, hence requires $A_{N-D(F)}$ and has probability at most $2^{-N+D(F)}$. A union bound over $T$ trials and averaging over $F$ give
$\Pr(\text{any success by trial }T\mid\mathcal E)\le T2^{-N}\E[2^{D(F)}\mid\mathcal E]$.
Apply~\eqref{eq:forcedmoment} with $T=1$ and $T=\floor{2^{(1-\delta)N}}$, using $m=O(N\log\log N/\log N)$.
\end{proof}

For any fixed $0<\delta<1$, set $j=\ceil{\delta N}-m$. Since $m=o(N)$, we have $j\ge m$ for large $N$. Thus $D(F)\le m+B(s)$ and the tail bound above give
\[
 \Pr(D(F)\ge\delta N\mid\mathcal E)
 \le \Pr(B(s)\ge j\mid\mathcal E)
 \le C_0K^{-4j}=2^{-\Omega_\delta(N\log\log N)}.
\]

Uniqueness determines every bit globally, yet even the best order typically saves only $o(N)$ guesses by direct unit implications. Each guess saved doubles the success probability for a fixed order using all available unit implications. The exponential moment keeps the average gain within $2^{o(N)}$ even after accounting for rare favorable formulas.

Both bounds point to rate one. Direct conflicts leave $2^{N-o(N)}$ prefixes on companions, and direct implications typically leave $N-o(N)$ bits to guess on mothers. Neither mechanism saves the linear term in the exponent that a smaller rate requires. Typical SRK-ESH conjectures that this limit persists for unrestricted deterministic algorithms.

These search bounds use additional random properties beyond~\eqref{eq:typ}. The density reduction needs only~\eqref{eq:typ} as its support condition.

\subsection{Limits of existing SAT algorithm analyses}\label{sec:limits}

Fang et al.~\cite[Sections 7.2.2 and 7.2.3]{FLL} explain why the analyses of basic PPZ, Sch\"oning's random walk and OpenAI's fixed-width counting algorithm~\cite{OAI} yield no fixed proportional saving in the exponent at logarithmic width. We examine three further techniques at the parameters of~\eqref{eq:srk}: PPSZ, deterministic local search with covering codes, and dynamic programming on tree decompositions. Write $K=K_N$.

\paragraph{PPSZ.}
Unlike basic PPZ, PPSZ~\cite{PPSZ} can infer values from several clauses. For a permutation $\rho$ chosen before guessing, let $f(\rho)$ count forced variables along the unique solution path. With independent fair guesses, success has probability $2^{-N}\E_\rho 2^{f(\rho)}$~\cite[Observation 1.2]{Scheder}. Saving $\delta N$ through this mechanism requires $\log\E_\rho 2^{f(\rho)}\ge\delta N$, so even rare favorable orders matter. The classical fixed-width saving coefficient $s_k=\pi^2/(6k)+o(1/k)$ tends to zero~\cite[Theorem 1.3]{Scheder}. For direct unit propagation, Proposition~\ref{pr:force} bounds the exponential moment even after maximizing over orders. Inferences combining several clauses require separate analysis.

\paragraph{Deterministic covering codes.}
Deterministic local search restricts the space $\mathcal H$ to be covered~\cite{Liu}. Cui, Liu and Yu~\cite[Section 6]{CLY} select at most $N/K$ disjoint clauses. Each disjoint block uses at least one and adds one center clause. Thus at most $2N/K$ clauses each exclude a $2^{-K}$ fraction of the cube. For any covering by Hamming balls of radii $r_i$,
\[
 \frac{|\mathcal H|}{2^N}\ge 1-\frac{2N}{K2^K}=1-o(1),
 \qquad
 \sum_i(K-1)^{r_i}\ge |\mathcal H|(1-1/K)^N=2^{N-o(N)}.
\]
Indeed the binomial theorem bounds each ball's size by $(K-1)^{r_i}(1+1/(K-1))^N$. The bound concerns the weighted cost of the cover. Pruning within a ball can reduce the actual search time.

\paragraph{Dynamic programming on tree decompositions.}
Two variables are adjacent in the primal graph if they share a clause. With $M=M_N$, a union bound over pairs gives
\[
 \Pr(\text{the primal graph is incomplete})
 \le \binom N2\exp\!\left(-\frac{MK(K-1)}{N(N-1)}\right)=o(1).
\]
By Proposition~\ref{pr:evidence} this remains $o(1)$ given uniqueness and typical supports. All companions share the graph, hence typically have treewidth $N-1$. Every tree decomposition of a complete graph has a bag containing all $N$ variables. A dynamic program that explicitly tabulates one entry per assignment to this bag therefore uses $2^N$ entries.

At logarithmic width, none of these three analyses guarantees a fixed proportional saving in the exponent. PPSZ would need stronger inference to make $\log\E_\rho 2^{f(\rho)}$ linear in $N$ on typical mothers. The covering construction leaves almost the entire cube to be covered, and tree decomposition leaves all $N$ variables together in a single bag.

\subsection{The Typical SRK-ESH hypothesis}

SRK-ESH~\cite[Section 7.2]{FLL} predicts rate one even for algorithms sharing work across prefixes. Since $\PP_{\rm typ}\subseteq\PP$, restriction and exhaustive search give $\gamma(\PP_{\rm typ})\le\gamma(\PP)\le1$. Under SRK-ESH the additional assertion is precisely equality of the two rates. Even an exponentially rare set can determine the worst-case rate.

Why expect equality? Conditional on uniqueness, the restriction discards exponentially little probability mass and keeps every retained mother together with all its legal companions (Proposition~\ref{pr:evidence}). Every retained pair preserves the local ambiguity. The additional properties used in the proof and search lower bounds hold jointly with high probability in this ensemble. We conjecture that the restriction also preserves the worst-case rate.

\begin{assumption}[Typical SRK-ESH]\label{as:typ}
Fix the source parameters $a>1$ and $\lambda_0>0$ in~\eqref{eq:srk}. For every fixed $\delta>0$, no uniform deterministic algorithm decides all inputs in $\PP_{\rm typ}$ in time $O^*(2^{(1-\delta)N})$. Equivalently, $\gamma(\PP_{\rm typ})=1$.
\end{assumption}

The source family stays fixed across all target densities. For the reduction, \eqref{eq:typ} alone suffices. We use it to bound how many clauses survive a partial assignment, uniformly over all signings.

\section{From Typical Supports to Weighted Concentration}
\label{sec:weights}

\begingroup\interlinepenalty=10000
A branch stays open as long as no clause is falsified. Every clause already satisfied disappears from the residual formula. Thus many branches can stay open even when each of them leaves few clauses. To quantify this effect we need to count clauses that meet the remaining variables in only part of their support.\par
\endgroup

Suppose we retain the variables in $T$ and assign all others independently and uniformly. Each variable of a clause outside $T$ halves the probability that the assigned literals leave the clause unsatisfied. We obtain these weights by averaging the count in~\eqref{eq:typ}, which directly controls only clauses contained entirely in a given set.

\subsection{Weighted concentration on small variable sets}

\begin{definition}\label{def:w}
For the indexed support hypergraph $G=(S_i)_{i=1}^M$ on $[N]$, put
\begin{equation}\label{eq:w}
 W_G(T)=\sum_{i=1}^M 2^{-|S_i\setminus T|},\qquad
 \Lambda_G(s)=\max_{T\subseteq[N],\ |T|\leq s} W_G(T).
\end{equation}
\end{definition}

A clause contained in $T$ contributes one. A clause with $j$ variables outside $T$ contributes $2^{-j}$. Equivalently, if $U$ consists of $T$ and an independent fair sample of the remaining variables, then
\begin{equation}\label{eq:inside}
 W_G(T)=\E e_G(U),\qquad e_G(U)=|\{i:S_i\subseteq U\}|.
\end{equation}
Identity~\eqref{eq:inside} converts the count of clauses available for direct conflict checks into the expected number of clauses surviving a restriction. Averaging matters here. An exceptional half-size set can have many internal clauses without materially affecting this expectation.

When all clauses have width $K_N$ and their number is as in~\eqref{eq:srk}, $W_G(\varnothing)=\Theta(N)$. If a set $T$ contains $h$ variables from each of $m$ clauses, those clauses alone contribute at least $m2^{h-K_N}$. Many moderately large intersections can therefore have the same effect as fewer complete supports.

\subsection{A uniform bound on weighted clause counts}

\begin{proposition}\label{pr:pool}
Every support system satisfying~\eqref{eq:uniform} obeys, for $0<\rho<\sigma$,
\begin{equation}\label{eq:pool}
 \Lambda_G(\rho N)\leq 4N+4M2^{-K}(1+\rho/\sigma)^K .
\end{equation}
\end{proposition}
\begin{proof}
Fix $T$ of size at most $\rho N$ and form $U$ as in~\eqref{eq:inside}. Take the expectation of~\eqref{eq:uniform} over $U$, keeping $G$ fixed. To evaluate the expectation of the $i$th summand of $\mu(U)$, take a fresh uniform $K$-set $S$ in $V_i$. Then
\[
 \Pr(S\subseteq U)=2^{-K}\E_S 2^{|S\cap T|}.
\]
Write the points of $S$ in a uniform random order. Expand $2^{|S\cap T|}$ as the product of $K$ factors $1+\mathbf1_{\{x\in T\}}$. The probability that any $j$ prescribed positions all fall in $T$ is at most $(|T\cap V_i|/|V_i|)^j$ by sampling without replacement. The expansion sums to at most $(1+\rho/\sigma)^K$. This proves~\eqref{eq:pool}.
\end{proof}

At $K=K_N$ and $M=M_N$ from~\eqref{eq:srk}, the bound is
\[
 4N+O(N^{1+a\log(1+\rho/\sigma)}).
\]
For each fixed $b>0$, choose $\rho>0$ so small that $a\log(1+\rho/\sigma)<b/2$. Then $\Lambda_G(\rho N)\leq N^{1+b/2}$ for large $N$. The event~\eqref{eq:uniform} is independent of $b$. Only the size of the sets used in the moment estimate changes with $b$.

\subsection{Overlapping variable pools and tail bounds}

Proposition~\ref{pr:pool} allows arbitrarily many overlapping pools. The algorithm in Section~\ref{sec:support} uses the resulting bound on $\Lambda_G$ and works directly with the input formula.

\begin{example}\label{ex:half}
For even $N$, let $V$ be the first $N/2$ variables. Choose half the supports inside $V$ and the rest from $[N]$, independently within these pools. Then $e_G(V)\geq\floor{M/2}$ deterministically. At the source parameters this is much larger than $N+M2^{-K}=O(N)$, the scale predicted at $V$ by the single full pool. Yet Proposition~\ref{pr:pool} applies with $\sigma=1/2$ with high probability. Among the full-pool supports the expected fraction that miss one of the halves is at most $2^{1-K}$. By Markov's inequality a $1-o(1)$ fraction meet both halves with high probability. Thus the example also has $\Theta(M)$ crossing clauses.
\end{example}

For comparison, one can estimate the rarity of an exceptional set directly, without first demanding~\eqref{eq:uniform}. This gives a sharper probability for a specified threshold.

\begin{proposition}\label{pr:tail}
At the source parameters, fix $v>0$ and choose $0<\rho<\sigma$ with $a\log(1+\rho/\sigma)<v$. In the independent pool model,
\[
 \Pr(\Lambda_G(\rho N)>N^{1+v})
 \leq \exp\big(-\Omega(N^{1+v}\log N)\big).
\]
\end{proposition}
\begin{proof}
For fixed $T$ the terms of $W_G(T)$ are independent variables in $[0,1]$. The expansion in Proposition~\ref{pr:pool} bounds their total mean $\mu_T$ by $O(N^{1+v'})$, where $v'=a\log(1+\rho/\sigma)<v$. For $x>\mu_T$, the bound $\Pr(W_G(T)\geq x)\leq(e\mu_T/x)^x$ follows by applying Markov's inequality to the exponential moment and using $e^{ty}\leq 1+y(e^t-1)$ for $0\leq y\leq1$ and $t>0$. Take $x=N^{1+v}$ and sum over all $T$. The factor $2^N$ is absorbed by the strict gap $v-v'$.
\end{proof}

The reduction below needs a deterministic bound for every support system in the promise.

\section{Deterministic Reduction of Clause Density}
\label{sec:support}

We retain $n=\floor{pN}$ variables for a small fixed $p>0$ and enumerate assignments to the other $N-n$ variables. If a solver saves $\delta n$ bits in the exponent on the residual formulas, the enumeration and solver together cost $2^{N-\delta n+o(N)}$. Branches that exceed the clause budget can be searched exhaustively provided their fraction is exponentially small. We control width on every branch and count exceptions to the density bound by a moment estimate.

\subsection{Deterministic width reduction}

\begin{lemma}\label{le:width}
Fix $A,a,D,d>0$ and assume $K\leq\ceil{A\log N}$ and $M\leq DN^{1+a}$. For any sufficiently small fixed rational $p>0$, one can find in deterministic time $\poly(N+|F|)$ a set $R$ of $\floor{pN}$ variables such that
\[
 |S_i\cap R|\leq (d/2)\log N \qquad\text{for every }i.
\]
\end{lemma}

\begin{proof}
Choose a rational $0<d_0<d/2$ and put $t=1+\floor{d_0\floor{\log N}}$. For a uniform set $R$ of the stated size, the probability that a prescribed $t$-set belongs to $R$ is at most $p^t$, by sampling without replacement. Since $t>d_0\floor{\log N}\geq d_0(\log N-1)$ and $0<p<1$, we obtain
\[
 \Pr(|S_i\cap R|\geq t)
 \leq \binom{|S_i|}{t}p^t
 \leq 2p^{-d_0}N^{A+d_0\log p}.
\]
Choose $p$ so that $1+a+A+d_0\log p<0$. The expected number of violations is then below one for all sufficiently large $N$.

Decide membership in $R$ one variable at a time, keeping its final size fixed. For either feasible decision, the conditional probability of a violation at a given clause is a hypergeometric tail. All tails at a step can be evaluated exactly using binomial coefficients of $O(N)$ bits with a common denominator. Choose a decision that does not increase the conditional expectation. At the end the number of violations is a nonnegative integer below one.
\end{proof}

Enumerating all assignments outside $R$ reduces the width on every branch. The retained variable count $n$ satisfies $\log n=\log N+O(1)$. Thus $(d/2)\log N\leq \ceil{d\log n}$ for all large $N$.

\subsection{High moments of surviving clause counts}

Fix $R\subseteq[N]$. Assign all variables outside $R$ independently and uniformly. Say that a clause survives if no assigned literal satisfies it. This count includes clauses that become empty. Let $I_i$ indicate survival and $Y=\sum_i I_i$. The remaining formula can have fewer clauses after simplification.

\begin{lemma}[Moment bound]\label{le:moment}
For any fixed signing, any maximum width $K$, and every integer $r\geq1$,
\begin{equation}\label{eq:moment}
 \E Y^r\leq\prod_{j=0}^{r-1}\Lambda_G(|R|+jK)
 \leq\Lambda_G(|R|+(r-1)K)^r.
\end{equation}
\end{lemma}
\begin{proof}
Expand $Y^r$ over ordered tuples of indices, allowing repetitions. For a tuple $(i_1,\ldots,i_r)$, simultaneous survival prescribes the values of all variables in $(\bigcup_{\ell=1}^r S_{i_\ell})\setminus R$. If two prescriptions disagree, the probability is zero. Otherwise it is exactly two to the negative cardinality of that union outside $R$. With $T_0=R$ and $T_j=T_{j-1}\cup S_{i_j}$, this gives
\[
 \E Y^r\leq
 \sum_{i_1,\ldots,i_r}\prod_{j=1}^r 2^{-|S_{i_j}\setminus T_{j-1}|}.
\]
For fixed $i_1,\ldots,i_{r-1}$, summation over $i_r$ gives $W_G(T_{r-1})\leq\Lambda_G(|R|+(r-1)K)$. Repeat from right to left and use monotonicity. A repeated support adds no variables at its second occurrence, as required.
\end{proof}

For the all-positive signing there is no conflict of prescriptions. The sum before the successive maxima is then exact. In particular, for every integer $r$ and fixed $R$, the all-positive signing maximizes the raw moment. The union of the exposed supports accounts for dependencies among the indicators $I_i$.

\subsection{A reduction to any fixed positive density exponent}

\begin{theorem}\label{th:poly}
Fix $A,D,a,d,b>0$, $0<\rho<1$ and $0<\xi<b$. Suppose $\FF(\ceil{d\log n},\floor{n^{1+b}})$ admits a fixed saving. There is a uniform deterministic algorithm with a fixed saving on all signings of all supports with
\begin{equation}\label{eq:good}
 K\leq\ceil{A\log N},\qquad M\leq DN^{1+a},\qquad
 \Lambda_G(\rho N)\leq N^{1+b-\xi}.
\end{equation}
The algorithm need not test the last inequality. If the target solver is correct only on formulas with at most one solution, the conclusion holds on the source inputs with at most one solution.
\end{theorem}

\begin{proof}
Let $\delta>0$ be a saving on the target family. Apply Lemma~\ref{le:width} with a sufficiently small rational $p<\rho/2$, giving $n=\floor{pN}$ retained variables. Every residual formula satisfies the target width bound for large $N$. In the analysis set
\[
 K_*=\ceil{A\log N},\qquad
 r=\floor{\frac{\rho N}{2K_*}}.
\]
For large $N$ this is a positive integer and $|R|+(r-1)K_*\leq\rho N$. By Lemma~\ref{le:moment},
\[
 \Pr(Y>n^{1+b})\leq
 \left(\frac{N^{1+b-\xi}}{n^{1+b}}\right)^r
 \leq 2^{-(\rho\xi/(2A)-o(1))N}.
\]
Indeed the logarithm of the quantity in parentheses is $-\xi\log N+O(1)$, and $r=(\rho/(2A)+o(1))N/\log N$.

Enumerate all $2^{N-n}$ assignments outside $R$. Reject branches containing an empty clause. If the surviving count is within the target budget, call the assumed algorithm. Otherwise search the $n$ retained variables exhaustively. The respective total costs are at most
\[
 2^{N-\delta n+o(N)}\quad\text{and}\quad
 2^{(1-\rho\xi/(2A)+o(1))N}.
\]
For the promise version, every residual solution extends to a source solution by adjoining the assigned values. Distinct residual solutions give distinct extensions. Thus each solver call has at most one solution whenever the source does. Keeping all $n$ unassigned variables in the declaration preserves this correspondence.

For a threshold executable with integer arithmetic, fix any rational $b'$ strictly between $b-\xi$ and $b$, and compare $Y$ with $n^{1+b'}$ by raising both sides to a fixed integer power. The same calculation then uses $\xi'=b'-(b-\xi)>0$. By taking $b'$ sufficiently close to $b$, any prescribed saving below $\min\{p\delta,\rho\xi/(2A)\}$ is achieved.
\end{proof}

A fixed moment would convert the factor $N^{-\xi}$ into a polynomial tail, which would leave too many exhaustive searches. A moment of order $N/\log N$ still exposes only a small linear set of variables and yields an exponentially small tail.

\subsection{Sign-sensitive moment bounds}

For a partial assignment $z$ on $T\subseteq[N]\setminus R$, write $F|_z$ for the restricted formula. Define
\[
 W_{F,R}(T,z)=
 \sum_{i:\ C_i\ {\rm not\ satisfied\ by}\ z}
        2^{-|S_i\setminus(R\cup T)|}.
\]
This is the conditional expected surviving count when $z$ is fixed and the unassigned variables outside $R$ are drawn uniformly. Let
\[
 L_{F,R}(s)=\max_{\substack{T\subseteq[N]\setminus R,\ |T|\leq s\\
                  z\in\{0,1\}^{T},\ F|_z\ {\rm has\ no\ empty\ clause}}}
 W_{F,R}(T,z),
\]
with an empty maximum equal to zero. If $\mathcal A$ denotes the event that the full assignment outside $R$ leaves no empty clause, set $\widetilde Y=Y\mathbf1_{\mathcal A}$.

\begin{lemma}\label{le:sign}
For every integer $r\geq1$,
\[
 \E\widetilde Y^r\leq\prod_{j=0}^{r-1}L_{F,R}(jK).
\]
\end{lemma}
\begin{proof}
For each tuple prefix of length $j$, let $T_j$ be the union of its supports outside $R$. Drop prefixes with conflicting prescriptions. A remaining prefix specifies a unique assignment $z_j$ on $T_j$. Drop it also if $F|_{z_j}$ contains an empty clause, since no extension can belong to $\mathcal A$.

Give each retained prefix weight $2^{-|T_j|}$. The empty prefix has weight at most one. A child indexed by $i$ can be retained only when $z_j$ has not satisfied $C_i$. The ratio of its weight to its parent's weight is $2^{-|S_i\setminus(R\cup T_j)|}$. Thus the sum of child weights is at most the parent weight times $L_{F,R}(jK)$. At depth $r$ each term in the expansion of $\E[Y^r\mathbf1_{\mathcal A}]$ is bounded by its prefix weight or is zero. Iterating the weight bound proves the claim.
\end{proof}

Each retained prefix carries its original product-measure weight. The proof discards prefixes that already falsify a clause and sums the remaining weights directly. This gives the truncated moment bound even when conditioning on $\mathcal A$ introduces dependencies among the bits.

\begin{corollary}\label{co:sign}
In Theorem~\ref{th:poly} the last condition of~\eqref{eq:good} may be replaced by $L_{F,R}(\rho N/2)\leq N^{1+b-\xi}$ for the set $R$ selected by the reduction.
\end{corollary}
\begin{proof}
Apply Lemma~\ref{le:sign} at the same order $r$. Only branches in $\mathcal A$ can require exhaustive search.
\end{proof}

For example, if many clauses are supported entirely outside $R$, a partial assignment that falsifies one of them already removes its prefix. In the unsigned estimate such prefixes still contribute. This distinction is useful when considering highly concentrated supports.

\subsection{Surviving assignments and residual clause density}
\label{sec:joint}

We compare the two counts on the same level of the search tree. Choose the retained variables from the supports alone. For each signing $F$, let $\mathcal A$ be the event that a uniform assignment $z$ outside $R$ leaves no empty clause. Let $Y$ count the original clause positions with no literal made true by $z$. On $\mathcal A$, these are precisely the nonempty clauses remaining before any further simplification.

\begin{corollary}[Surviving assignments with lower-density residual formulas]\label{co:joint}
At the source parameters~\eqref{eq:srk}, fix $d>0$ and $0<b<a$. There is a rational constant $p\in(0,1)$ such that, with probability $1-o(1)$ over the random supports, a deterministic polynomial-time procedure selects a set $R$ of $n=\floor{pN}$ variables for which the following hold simultaneously for every signing $F$. Every residual formula has width at most $\ceil{d\log n}$, and
\begin{align}
 \Pr_z(Y>n^{1+b}\mid\mathcal A)&\leq 2^{-\Omega(N)},\label{eq:jointtail}\\
 \bigl|\{z\in\{0,1\}^{[N]\setminus R}: z\in\mathcal A,\ Y(z)\leq n^{1+b}\}\bigr|
 &=2^{N-n-o(N)}.\label{eq:jointcount}
\end{align}
The same conclusion holds with high probability conditional on a uniquely satisfiable mother with typical supports, simultaneously for the mother and all its legal companions.
\end{corollary}

\begin{proof}
Choose $0<\rho<1/2$ with $a\log(1+\rho)<b/2$. Apply Lemma~\ref{le:width} with $A=a$ and a sufficiently small rational $p<\rho/2$. The resulting $R$ depends only on the supports and gives the asserted width bound. Put $U=[N]\setminus R$. For large $N$, $|U|\leq (1-p/2)N$. Intersect the typical support event~\eqref{eq:typ} with the event of Theorem~\ref{th:survive} for $\eta=p/2$. This intersection has probability $1-o(1)$. Fix supports in it. For every signing,
\[
 \Pr_z(\mathcal A)=2^{-|U|}Z_F(U)\geq 2^{-o(N)}.
\]
Proposition~\ref{pr:pool} with $\sigma=1$ gives $\Lambda_G(\rho N)\leq N^{1+b/2}$ for large $N$. The moment estimate in the proof of Theorem~\ref{th:poly}, with $\xi=b/2$, therefore gives
\[
 \Pr_z(Y>n^{1+b})\leq 2^{-(\rho b/(4a)-o(1))N}.
\]
This estimate uses only the supports and the uniform choice of $z$. Dividing by the lower bound on $\Pr_z(\mathcal A)$ gives
\[
 \Pr_z(Y>n^{1+b}\mid\mathcal A)
 \leq\frac{\Pr_z(Y>n^{1+b})}{\Pr_z(\mathcal A)}
 \leq 2^{-(\rho b/(4a)-o(1))N}.
\]
In particular, no independence of the bits of $z$ after conditioning is needed. Multiplying $Z_F(U)$ by the conditional fraction with $Y\leq n^{1+b}$ gives~\eqref{eq:jointcount}. The estimates are uniform in the signs. The final assertion follows from Proposition~\ref{pr:evidence}, since the conditioning event has probability tending to $\lambda_0e^{-\lambda_0}>0$ and legal replacements preserve the supports.
\end{proof}

Corollary~\ref{co:joint} links two questions at the same search depth. Why does direct pruning achieve so little? On a companion, ordered search with $U$ first must reach every assignment in~\eqref{eq:jointcount}, although none extends to a solution. How much hardness can we transfer? The same support analysis shows that almost all surviving branches meet the lower density budget, and the cost of the exceptions enters the rate bound in Theorem~\ref{th:quant}.

The count in~\eqref{eq:jointcount} is of assignments. Different assignments may produce the same residual formula, and the reduction charges each call separately. Theorem~\ref{th:poly} uses only the upper bound on the cost of exceptional branches, so it applies even when few branches remain open.

\section{The Density Phase Transition for SAT}
\label{sec:phase}

We apply the reduction to the single family fixed in Assumption~\ref{as:typ}. We first establish the algorithmic endpoint, which requires no promise.

\subsection{Subexponential time at bounded density}

\begin{lemma}\label{le:linear}
For each fixed $D>0$, CNF formulas with at most $Dn$ clauses and arbitrary width can be decided in deterministic time $2^{o(n)}\poly(|F|)$.
\end{lemma}
\begin{proof}
We include a width reduction to make explicit the use of the fixed-width algorithm~\cite{OAI}. See also~\cite[Appendix A]{CMZ}. Fix an integer $k\geq2$. Whenever a clause has more than $k$ literals, select $k$ of them. One child replaces the clause by the disjunction of the selected literals. The other sets all selected literals to false and simplifies the entire formula. Every satisfying assignment belongs to one of the children.

There are at most $Dn$ steps of the first kind along a path, since each permanently shortens a distinct long clause to width at most $k$. At most $n/k$ steps of the second kind are possible. The number of leaves is bounded by
\[
 \sum_{j\leq n/k}\binom{\ceil{Dn}+\floor{n/k}}{j}
 \leq 2^{O_D(n\log k/k)}
\]
for large fixed $k$. At a leaf, split each clause longer than three into a chain of 3-clauses using fresh variables. This preserves satisfiability and introduces at most $kDn$ variables. For each fixed $k$ the deterministic 3SAT algorithm of~\cite{OAI} thus takes $2^{o(n)}$ time at a leaf.

To obtain a single algorithm, simulate these procedures for all integers $2\leq k\leq n$ in round-robin order and return the first answer. Each procedure is correct and uses the same 3SAT solver. For any $\epsilon>0$ there is a fixed $k$ for which the branching exponent is below $\epsilon/2$. For all sufficiently large $n$ that procedure participates and finishes within $2^{\epsilon n}$ steps including the polynomial simulation overhead. Since $\epsilon$ is arbitrary, the running time is subexponential.
\end{proof}

\subsection{The transition at density exponent zero}

\begin{theorem}[Density phase transition]\label{th:phase}
Assume Typical SRK-ESH for one fixed pair of source parameters. For any fixed $d,D>0$, let $\gamma_{d,D}(b)$ be the optimal exponential rate for general CNF formulas with at most $\ceil{d\log n}$ literals per clause and at most $\floor{Dn^{1+b}}$ clauses. Then
\begin{equation}\label{eq:phase}
 \gamma_{d,D}(b)=
 \begin{cases}
 0 & \text{if } b=0,\\
 1 & \text{if } b>0 \text{ is fixed}.
 \end{cases}
\end{equation}
The same rates hold when the input is promised to have at most one satisfying assignment. The first case is unconditional.
\end{theorem}

\begin{proof}
Lemma~\ref{le:linear} gives the first case. Fix $b>0$ and choose $0<b_0<b$. For sufficiently large $n$, $n^{1+b_0}\leq Dn^{1+b}$. Suppose a solver has a fixed saving at the latter bound, even if it is required to be correct only on inputs with at most one solution. It then has the same saving at the former bound.

Choose $0<\rho<1/2$ with $a\log(1+\rho)<b_0/2$. For every member of $\PP_{\rm typ}$, Proposition~\ref{pr:pool} with $\sigma=1$ gives
\[
 \Lambda_G(\rho N)\leq 4N+4M_N 2^{-K_N}(1+\rho)^{K_N}
 \leq N^{1+b_0/2}
\]
for sufficiently large $N$. Every source input has at most one solution. Applying the promise version of Theorem~\ref{th:poly} with target exponent $b_0$ and $\xi=b_0/2$ yields a fixed saving on $\PP_{\rm typ}$, contradicting Assumption~\ref{as:typ}. The lower bound carries over to general formulas by inclusion, and exhaustive search gives the matching upper bound.
\end{proof}

For example, at the same logarithmic width, $100n$ clauses admit subexponential time, whereas a bound of $n^{1.001}$ has rate one under Assumption~\ref{as:typ}. The unrestricted versions in both cases allow arbitrary formulas within the stated bounds. Only the source promise carries a support condition. The jump in~\eqref{eq:phase} compares the rates obtained by first fixing $b$ and then letting $n$ tend to infinity.

\subsection{Unconditional quantitative transfer of hardness}
\label{sec:quant}

We now leave the source rate unspecified. Write $\gamma_s=\gamma(\PP_{\rm typ})$ and let $\gamma_t$ denote either target rate in Theorem~\ref{th:phase} at a fixed $b>0$. The deficits $\varepsilon=1-\gamma_s$ and $\delta=1-\gamma_t$ measure the best proportional savings, whether attained or approached.

\begin{theorem}[Quantitative transfer]\label{th:quant}
For the source parameters in~\eqref{eq:srk} and any $d,D,b>0$, put
\[
 \rho=\min\{1/4,b/(8a)\},\qquad
 p_*=\min\{\rho/2,2^{-4(1+2a)/d}\},\qquad
 h=\rho b/(4a).
\]
Unconditionally,
\begin{equation}\label{eq:deficits}
 1-\gamma_s\ \geq\ \min\{p_*(1-\gamma_t),h\}.
\end{equation}
In particular, if $\gamma_s\geq 1-\varepsilon_0$ for some $\varepsilon_0<h$, then $\gamma_t\geq 1-\varepsilon_0/p_*$.
\end{theorem}

\begin{proof}
Take $b_0=3b/4$ and $\xi=b/2$. The target budget includes $n^{1+b_0}$ clauses for large $n$. Since $a\log(1+\rho)\leq b/(8\ln 2)<b/4$, Proposition~\ref{pr:pool} gives $\Lambda_G(\rho N)\leq N^{1+b_0-\xi}$ for large $N$. In Lemma~\ref{le:width} take $A=a$ and rational $d_0\in(d/4,d/2)$. Every rational $0<p<p_*$ satisfies $1+2a+d_0\log p<0$, as required there.

If $\delta=0$ the inequality is immediate. Otherwise, for each $0<\delta'<\delta$ a target solver achieves saving $\delta'$ by the definition of the infimum. To implement the threshold in Theorem~\ref{th:poly}, choose a fixed rational $b'$ with $b_0-\xi<b'<b_0$. Writing $b'=u/v$ with positive integers $u,v$, call the solver only when $Y^v\leq n^{u+v}$. This integer comparison keeps the number of clauses within the target budget for all sufficiently large $n$. The moment estimate now uses the gap $b'-(b_0-\xi)$ and yields every source saving below
\[
 \min\left\{p\delta',\,\frac{\rho}{2a}\bigl(b'-(b_0-\xi)\bigr)\right\}.
\]
The parameters $\rho$ and $r$ occur only in the analysis. Taking suprema as $b'\uparrow b_0$, $p\uparrow p_*$ and $\delta'\uparrow\delta$ gives~\eqref{eq:deficits}, since $\rho\xi/(2a)=h$. Each fixed choice uses a uniform algorithm. If $1-\gamma_s\leq\varepsilon_0<h$, then the minimum in~\eqref{eq:deficits} is attained by $p_*(1-\gamma_t)$, proving the last assertion.
\end{proof}

For instance, to exclude target time $O^*(2^{0.9n})$, it suffices that $\gamma_s>1-\min\{p_*/10,h\}$. The two terms measure different costs. The target solver saves time on the retained fraction of the variables, while the exceptional branches are limited by the moment estimate. For fixed $a,d$ and sufficiently small $b>0$,
\[
 p_*=\frac{b}{16a},\qquad h=\frac{b^2}{32a^2}.
\]
Thus the tolerance of this reduction tends to zero with $b$. A source rate strictly below one can give useful bounds at a specified density, while a single source of rate one excludes every fixed saving for every fixed $b>0$. This is the advantage of identifying a benchmark at the exhaustive-search limit.

\section{The Power Index of 3SAT and Unique-3SAT}
\label{sec:three}

For 3SAT and Unique-3SAT the exponential rate is zero~\cite{OAI}, yet under Typical SRK-ESH the power index in the variable count is one. A subexponential algorithm can have an exponent such as $n/\log n$, which exceeds $n^{1-\varepsilon}$ for every fixed $\varepsilon>0$ and all sufficiently large $n$. We rule out every such fixed decrease in power by choosing the density exponent in Theorem~\ref{th:phase} after fixing $\varepsilon$. The reduction preserves the exact number of solutions.

\subsection{A parsimonious reduction to bounded-occurrence 3SAT}

We use 3CNF for formulas of width at most three. Unique-3SAT asks whether a 3CNF with zero or one satisfying assignment has a solution. We count assignments on all declared variables. A reduction is parsimonious if it preserves the number of satisfying assignments.

\begin{lemma}\label{le:three}
Let $F$ have $N$ variables and $L$ literal occurrences. In polynomial time one can construct a 3CNF $G$ with $n=O(N+L)$ variables and $m=O(N+L)$ clauses such that each variable occurs at most three times. The satisfying assignments of $F$ and $G$ are in bijection.
\end{lemma}

\begin{proof}
An empty clause can be handled by returning $(z)\land(\neg z)$. Otherwise leave clauses of length at most three unchanged. For a clause $\ell_1\lor\cdots\lor\ell_k$ with $k\geq4$, introduce $k-3$ fresh variables $y_2,\ldots,y_{k-2}$ private to this clause. Require
\[
 y_2\leftrightarrow(\ell_1\lor\ell_2),\qquad
 y_j\leftrightarrow(y_{j-1}\lor\ell_j)\quad(3\leq j\leq k-2)
\]
and add the final clause $y_{k-2}\lor\ell_{k-1}\lor\ell_k$. Encode each equivalence $y\leftrightarrow(u\lor v)$ by
\[
 (\neg u\lor y)\land(\neg v\lor y)\land(u\lor v\lor\neg y).
\]
Once the original variables have been assigned, the equivalences force $y_j$ to equal the disjunction of the first $j$ literals. The final clause then has the value of the original clause. In particular, several true literals in one clause still give a unique extension. A clause of length $k\geq4$ contributes $3(k-3)+1$ clauses and $7(k-3)+3$ literal occurrences. Thus the intermediate formula has at most $7L$ occurrences.

To bound occurrences, use the variable-copy construction of Tovey~\cite{Tov}. For every variable with $t\geq2$ occurrences, including an auxiliary variable, replace its occurrences by distinct copies $x_1,\ldots,x_t$, keeping their signs. Add the binary clauses
\[
 (\neg x_i\lor x_{i+1})\quad(1\leq i\leq t),\qquad x_{t+1}=x_1.
\]
If any copy is true, the implications force all copies to be true. Otherwise all are false. The two possible constant vectors encode the two values of the former variable uniquely. Each copy occurs in one inherited clause and two implications. Variables with at most one occurrence are retained, including unused input variables.

The number of copies and the number of implications are each at most the intermediate occurrence count. The two bijections compose, and the final formula has at most $N+7L$ variables and at most $3n$ nonempty clauses.
\end{proof}

If every clause contained exactly three distinct variables and each variable occurred at most three times, any $s$ clauses would meet at least $s$ variables by incidence counting. Hall's theorem would then assign each clause a distinct variable that could be set to satisfy it. Our occurrence bound applies to the mixed clause lengths in Lemma~\ref{le:three}.

\subsection{A lower bound for sparse Unique-3SAT}

\begin{theorem}\label{th:three}
Assume Typical SRK-ESH. For every fixed $0<\varepsilon<1$, there is no uniform deterministic algorithm running in
\[
 2^{O(n^{1-\varepsilon})}(n+m)^{O(1)}
\]
time for Unique-3SAT on $n$ variables and $m$ clauses, even if each variable occurs at most three times and $m\leq3n$.
\end{theorem}

\begin{proof}
Suppose such an algorithm exists for some $\varepsilon$. Fix $b=\varepsilon/2$ and consider formulas on $N$ variables of width at most $\ceil{\log N}$ with at most $\floor{N^{1+b}}$ clauses and at most one solution. Their optimal rate is one by Theorem~\ref{th:phase}. Lemma~\ref{le:three} maps each such formula to an instance satisfying both the occurrence bound and the uniqueness promise, with
\[
 n+m=O(N^{1+b}\log N).
\]
Consequently
\begin{align*}
 n^{1-\varepsilon}
 & = O\big(N^{(1+b)(1-\varepsilon)}(\log N)^{1-\varepsilon}\big)\\
 & = O\big(N^{1-\varepsilon/2-\varepsilon^2/2}(\log N)^{1-\varepsilon}\big)
 =o(N).
\end{align*}
Including the construction and all polynomial factors, the total time is $2^{o(N)}$. This contradicts Theorem~\ref{th:phase}.
\end{proof}

The choice of $b$ explains the role of the density transition. At a fixed clause bound $N^{1+b}$, the size calculation above rules out a target power $p$ whenever $(1+b)p<1$. Having the lower bound for \emph{every} fixed $b>0$ lets us take any $p<1$. The source parameters in Assumption~\ref{as:typ} stay fixed throughout.

\subsection{Exponential rate and power index}
\label{sec:indices}

Theorem~\ref{th:three} rules out every fixed power below one in the exponent. To compare this bound with the subexponential upper bound, we adapt the power index of Stearns and Hunt~\cite{SH} to the variable count and define
\[
 \beta(\mathcal D)=\inf\{p\geq0:\mathcal D\text{ admits a uniform deterministic algorithm in }
 O^*(2^{O(n^p)})\text{ time}\}.
\]
Here $n$ counts variables, whereas the original power index uses input length. On sparse 3CNFs these sizes agree up to logarithmic factors when the variables occur in the input. Theorem~\ref{th:three}, exhaustive search and the fixed-width algorithm~\cite{OAI} give, under Typical SRK-ESH,
\begin{equation}\label{eq:indices}
 \gamma(\text{3SAT})=\gamma(\text{Unique-3SAT})=0,\quad
 \beta(\text{3SAT})=\beta(\text{Unique-3SAT})=1.
\end{equation}
The equalities persist under the occurrence and clause bounds of Theorem~\ref{th:three}. The rate asks how small the coefficient of $n$ in the exponent can be. The power index asks how small a power of $n$ suffices.

\section{A Pathwidth Phase Transition for 3SAT}\label{sec:pw}

Section~\ref{sec:three} measures time in the number of variables. How many variables are needed before 3SAT can require nearly exhaustive time in the pathwidth of its primal graph? We answer this question even for Unique-3SAT with at most three occurrences per variable.

\subsection{The transition in the number of variables}

A path decomposition of a graph is a sequence of bags covering all vertices and edges, with the bags containing each vertex forming an interval. Its width is the largest bag size minus one. Write $p$ for the minimum width over all decompositions of the primal graph, in which two variables are adjacent if they occur together in a clause. Throughout this section $O^*$ suppresses a polynomial in the full input length, including repeated clauses and the supplied decomposition. Duplicate clauses can be removed in polynomial time without changing the solution set or the primal graph.

For the transition we supply an optimal decomposition of polynomial size. For fixed $D>1$ and $b\ge0$, consider 3CNFs on $n\le Dp^{1+b}$ variables. Let $\pi_D(b)$ be the infimum of $c\ge0$ for which a uniform deterministic algorithm decides this family in time $O^*(2^{cp})$.

\begin{theorem}[Pathwidth phase transition]\label{th:pw}
For every fixed $D>1$, under Typical SRK-ESH,
\[
 \pi_D(b)=\begin{cases}
 0 & b=0,\\
 1 & b>0\text{ fixed}.
 \end{cases}
\]
The first equality is unconditional. Both rates hold also when there is at most one solution and each variable occurs at most three times.
\end{theorem}

With at most three occurrences per variable, the class at $b=0$ is empty for $1<D<7/6$ and $n\ge1$. Indeed, the primal graph has maximum degree at most six, so a greedy independent set has size at least $n/7$. Keeping its complement in every bag and adding one independent vertex at a time gives $p\le6n/7$. The lower bound for $b>0$ holds for every $D>1$.

The distinction between the two parameters matters even for sparse formulas. A subexponential algorithm in $n$ suffices at $n=O(p)$. For each fixed $b>0$, we use the density transition to keep $n$ below $Dp^{1+b}$ while retaining essentially one unit of pathwidth per source variable.

\subsection{Three occurrences suffice for pw-SETH}\label{sec:threepw}

Lampis~\cite[Theorem~5 and subsequent discussion, full version]{Lampis} proved that four occurrences suffice for pw-SETH and asked whether three allow a faster algorithm. Closing the implication cycles of Lemma~\ref{le:three} can nearly double the width, a cost tolerable for pw-ETH~\cite[Section~3.1]{LV} but liable to erase a saving in the exponential base.

Lampis~\cite[Lemma~16, full version]{Lampis} enforces consistency for monotone CSP assignments by counting each value on both sides of each bag. For Boolean implication chains, all endpoint differences are nonnegative, so it suffices to check that their sum is zero. A single counter, updated only at introductions and forgets, replaces all closing edges. We encode the counter itself with at most three occurrences per variable and a unique extension for each source solution.

\begin{theorem}\label{th:pwcopy}
Given a 3CNF on $n\ge1$ variables with $m$ clauses and any primal path decomposition of width $w$, one can construct in polynomial time a 3CNF with at most three occurrences per variable and a primal path decomposition of width at most $w+O(\log(w+2))$. The output has $O(m+n\log(w+2))$ variables and clauses, and the solutions are in bijection.
\end{theorem}
\begin{proof}
Start and end with an empty bag. Introduce each variable at its first bag and forget it after its last, performing forgets before introductions between bags. Check each clause once in a bag containing its variables, which exists by pairwise intersection of their intervals. Separate all operations into single events, ordering any repeated occurrences within a check arbitrarily. At most $w+1$ variables are active at any time.

Replace the $t_i$ occurrences of $x_i$ in check order by fresh copies, retaining signs. Impose the chain
\[
 a_i\to x_{i,1}\to\cdots\to x_{i,t_i}\to b_i
\]
with just $a_i\to b_i$ for an unused variable. Each arrow denotes a binary clause. A counter with $L=\ceil{\log(w+2)}$ bits starts and ends at zero. Add $a_i$ upon introduction and subtract $b_i$ upon forgetting. Reuse the same bits across checks. For old bits $u_j$ and new bits $v_j$, start with $h_0=a_i$ or $b_i$, respectively, and for $0\le j<L$ in increasing order impose
\[
 v_j=u_j\mathbin{\mathrm{XOR}}h_j,\qquad
 h_{j+1}=\begin{cases}
 u_j\land h_j & \text{for addition},\\
 \neg u_j\land h_j & \text{for subtraction}.
 \end{cases}
\]
For each gate exclude each of its four inconsistent triples by one clause. Let $U=\sum_{j=0}^{L-1}2^ju_j$ and $V=\sum_{j=0}^{L-1}2^jv_j$. For addition and subtraction, respectively, $v_j=u_j\pm(h_j-2h_{j+1})$. Multiplying by $2^j$ and summing gives
\[
 V=U+h_0-2^Lh_L \quad\text{or}\quad V=U-h_0+2^Lh_L.
\]
Unit clauses fix the initial and final states to zero and impose $h_L=0$ at each update. This rules out both overflow and underflow.

Thus $\sum_i(b_i-a_i)=0$ over the integers. Each summand is nonnegative, so every chain is constant and the inherited clauses give a source solution. Conversely, given a solution, set each chain to its source value. The counter then equals the sum of the active values, always between zero and $w+1$, and ends at zero. Every gate value is forced.

Each internal chain vertex occurs three times. For every other bit with $r\ge2$ occurrences use $r$ separate copies linked by a directed implication cycle, counting the chain edge at each endpoint among its occurrences. The cycle forces equality and preserves the bijection. Each state or carry bit has at most twelve copies (one producing gate and two consuming gates, with boundary units replacing missing gates), and each endpoint at most nine. Only the $2n$ updates require circuits, giving the claimed size.

Use one bag per event. Assign each inherited clause and its incoming chain edges to its check, and each last edge to the forget event. Assign gates and their units to the corresponding updates, boundary units to the first and last updates, and each cycle to the event creating its bit (the first update for the initial state), with $a_i$ created at introduction and $b_i$ at forgetting. Include each actual copy from the first event with a clause containing it through the last such event. This covers all edges and gives intervals.

Between events, each active chain retains only its current vertex, initially the chain-edge copy of $a_i$. Thus at most $w+1$ chain vertices enter an event from the preceding bag. A check adds at most three new chain vertices and holds one state, giving at most $w+1+3+12L$ vertices. An introduction adds at most nine copies of $a_i$. A forget event instead adds at most nine copies of $b_i$ before releasing the last chain vertex. Either update holds at most $24L$ copies of the two states and $12L$ copies of carries or borrows. Hence the width is at most $w+9+36\ceil{\log(w+2)}$.
\end{proof}

\begin{corollary}[Three-occurrence equivalence]\label{co:pwequiv}
For every fixed $1<c\le2$, 3SAT with a supplied primal path decomposition of width $w$ admits an $O^*(c^w)$ algorithm if and only if its restriction to at most three occurrences per variable does. In particular, ordinary pw-SETH is equivalent to its three-occurrence version. The same base equivalence holds separately for Unique-3SAT and for counting solutions of 3CNFs.
\end{corollary}
\begin{proof}
Restriction gives one direction. In the other, Theorem~\ref{th:pwcopy} preserves the number of solutions and $c^{w+O(\log(w+2))}=c^w(w+2)^{O(1)}$. Since $w<n$, the extra factor is polynomial.
\end{proof}

\paragraph{Logarithmic-width inputs.}
For a CNF on $N$ variables with $M$ clauses of width at most $K=O(\log N)$ we obtain a 3CNF $G$ with the same bijection and occurrence bound, size $O(N\log N+MK)$ and supplied width $N+O(\log N)$. Handle an empty clause as in Lemma~\ref{le:three}. Otherwise use its prefix disjunctions, grouping the checks for each source clause together. Introduce all original variables before the checks and forget them afterwards. Count only these variables. Split the private prefix variables by local implication cycles as needed and keep all their copies throughout their group. They have $O(K)$ total occurrences per group, so this adds $O(K)$ to the bag size and $O(MK)$ to the formula size. The prefix values and their copies are uniquely determined.

\subsection{Exact pathwidth and proof of the transition}

The preceding construction bounds pathwidth from above. To enforce $n\le Dp^{1+b}$ for the \emph{minimum} width, we also need a lower bound. We use a separate component whose optimum is known exactly.

\begin{lemma}[Unique formulas of prescribed pathwidth]\label{le:exactpw}
For every integer $P\ge2$, one can construct in time polynomial in $P$ a uniquely satisfiable 2CNF $H_P$ with $O(P\log P)$ variables and clauses and an optimal path decomposition of width $P$. Every clause uses two distinct variables and every variable occurs at most three times.
\end{lemma}

Appendix~\ref{app:pw} proves the lemma using a rearrangeable network. Disjoint paths between its terminals force a large bag in every decomposition.

In Corollary~\ref{co:pwequiv} the restricted algorithm may even require an optimal decomposition. For output width $w'$ from Theorem~\ref{th:pwcopy}, append a disjoint $H_P$ with $P=\max\{2,w'\}$. Concatenation gives width $P$, and restriction to $H_P$ proves optimality. The unique extra assignment preserves solution counts and $P\le w+O(\log(w+2))$.

\begin{proof}[Proof of Theorem~\ref{th:pw}]
For $b=0$, the fixed-width algorithm~\cite{OAI} takes $O^*(2^{o(n)})$ time, which is $O^*(2^{o(p)})$ since $n\le Dp$. For any $b$, standard dynamic programming keeps the extendible assignments to each bag, checking each clause in a bag containing its variables. Such a bag exists since the intervals of the variables in a clause pairwise intersect. Introducing and forgetting one vertex at a time gives time $O^*(2^p)$.

Fix $b>0$. Apply Theorem~\ref{th:phase} to formulas on $N$ variables of width at most $\ceil{\log N}$ with at most $N^{1+b/2}$ clauses and at most one solution. Let $G$ and its decomposition of width $P_0$ be as in the last paragraph of Section~\ref{sec:threepw} and set $P=\max\{N,P_0,2\}$. Conjoin $G$ with $H_P$ on fresh variables. The solution count is unchanged. Concatenating the decompositions gives width $P$, and restricting any decomposition to $H_P$ proves optimality. Thus the whole formula has
\[
 p=P=N+O(\log N),\qquad n=O(N^{1+b/2}\log N)=o(p^{1+b}).
\]
The auxiliary component fixes the width without requiring the component containing the original constraints to attain it. All variables obey the occurrence bound, so there are at most $3n$ clauses. The entire output, including the decomposition, has length polynomial in $N$. A solver taking $O^*(2^{(1-\delta)p})$ time for any fixed $0<\delta<1$ would decide the source in $2^{(1-\delta)N}N^{O(1)}$ time, contradicting Theorem~\ref{th:phase}.
\end{proof}

\subsection{A common foundation for SAT hardness hypotheses}
\label{sec:foundation}

\begin{figure}[htbp]
\centering\small
\setlength{\unitlength}{1pt}
\begin{picture}(430,91)
\put(45,49){\makebox(0,0){\bfseries\color{ink}Typical SRK-ESH}}
\put(95,49){\line(1,0){9}}
\put(104,31){\line(0,1){46}}
\put(104,77){\vector(1,0){12}}
\put(145,77){\makebox(0,0){SRK-ESH}}
\put(174,77){\vector(1,0){18}}
\put(222,77){\makebox(0,0){CNF-ESH}}
\put(252,77){\vector(1,0){30}}
\put(313,77){\makebox(0,0){pw-SETH}}
\put(344,77){\vector(1,0){28}}
\put(399,77){\makebox(0,0){pw-ETH}}
\put(104,31){\vector(1,0){13}}
\put(158,31){\makebox(0,0){\shortstack{Density transition\\{\footnotesize Theorem~\ref{th:phase}}}}}
\put(201,31){\line(1,0){14}}
\put(215,12){\line(0,1){38}}
\put(215,50){\vector(1,0){42}}
\put(313,50){\makebox(0,0){\shortstack{Pathwidth transition\\{\footnotesize Theorem~\ref{th:pw}}}}}
\put(313,60){\vector(0,1){9}}
\put(215,12){\vector(1,0){17}}
\put(269,12){\makebox(0,0){\shortstack{Unique-3SAT\\{\footnotesize Theorem~\ref{th:three}}}}}
\put(305,12){\vector(1,0){31}}
\put(386,12){\makebox(0,0){Weak ETH $\iff$ SH}}
\end{picture}
\caption{CNF-ESH already implies pw-SETH. The density transition also yields the restricted pathwidth lower bound and fixes the power index of sparse Unique-3SAT.}
\label{fig:implications}
\end{figure}
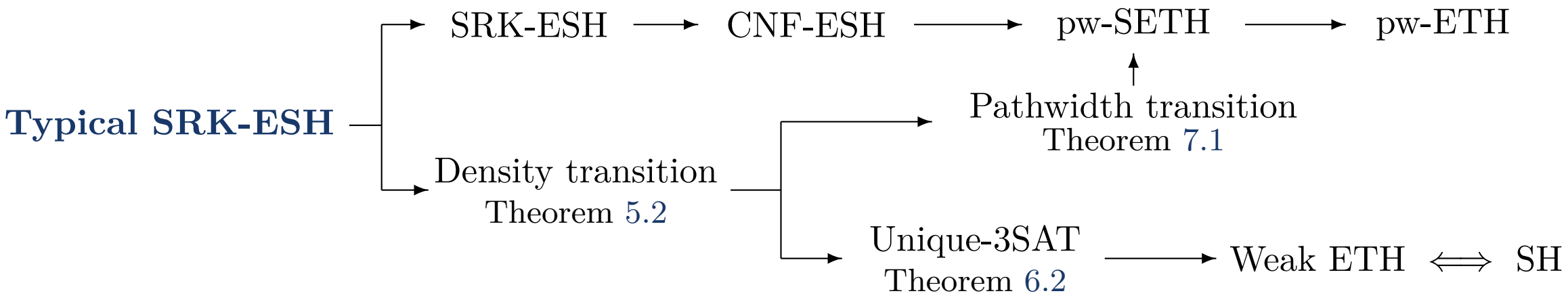

Figure~\ref{fig:implications} relates six hypotheses. For 3SAT on $n$ variables with a supplied primal path decomposition of width $w$, pw-SETH~\cite[Conjecture 1]{Lampis} excludes $O^*((2-\varepsilon)^w)$ time for every fixed $0<\varepsilon<1$, and pw-ETH~\cite[Definition 1]{LV} excludes $O^*(2^{o(w)})$ time. The supplied width need not be optimal. For general CNF-SAT on $N$ variables with input length $B$, CNF-ESH excludes $O(2^{(1-\delta)N}B^{O(1)})$ time for every fixed $0<\delta<1$. Weak ETH excludes $2^{n^{1-\varepsilon}}(n+m)^{O(1)}$ time for 3SAT for every fixed $0<\varepsilon<1$. The Satisfiability Hypothesis (SH) of Stearns and Hunt~\cite{SH} excludes $2^{B^{1-\varepsilon}}B^{O(1)}$ time for CNF satisfiability for every such $\varepsilon$. The MIT Hardness Group~\cite[Theorem 2.4]{MIT} proved the equivalence of Weak ETH and SH. We use the uniform deterministic versions throughout.

\begin{corollary}[A common foundation for SAT hardness hypotheses]\label{co:sh}
Typical SRK-ESH implies SRK-ESH, the general CNF-SAT exhaustive-search hypothesis, Weak ETH, the Satisfiability Hypothesis of Stearns and Hunt, pw-SETH and pw-ETH.
\end{corollary}
\begin{proof}
Since $\PP_{\rm typ}\subseteq\PP$, Typical SRK-ESH gives
$1=\gamma(\PP_{\rm typ})\leq\gamma(\PP)\leq1$,
which is SRK-ESH. Fu, Liu and Xu~\cite[Assumption 2.2 and Proposition 2.3]{FLX} observed that SRK-ESH implies CNF-ESH. Indeed, the formulas in $\PP$ have bit length polynomial in $N$, so restricting a faster general CNF algorithm to $\PP$ would preserve any fixed saving in the exponential rate.

For the ordinary pathwidth hypotheses CNF-ESH alone suffices. Start with all $N$ variables in one bag. The SAT-to-3SAT reduction of Lampis~\cite[Lemma 8, full version]{Lampis} increases the supplied width by at most two, since each bag needs at most two consecutive auxiliary variables. The output size is polynomial in $B$. A violation of pw-SETH would thus give time $(2-\varepsilon)^{N+1}B^{O(1)}$, contradicting CNF-ESH. Ordinary pw-SETH implies pw-ETH and, by Corollary~\ref{co:pwequiv}, already suffices for the three-occurrence lower bound. Theorem~\ref{th:pw} adds the variable bound and the uniqueness promise simultaneously.

By~\eqref{eq:indices}, 3SAT has power index one, which gives Weak ETH. Theorem~\ref{th:three} gives the same lower bound on sparse Unique-3SAT. On the same instances the usual indexed encoding has $B=O(n\log(n+2))$. An algorithm contradicting SH would therefore run in $2^{O(n^{1-\varepsilon/2})}$ time on them, again contradicting Theorem~\ref{th:three}.
\end{proof}

The treewidth analogue, tw-SETH~\cite{LamTree}, excludes $O^*((2-\varepsilon)^t)$ time for 3SAT given a polynomial-size primal tree decomposition of width $t$, for every fixed $0<\varepsilon<1$. Since every path decomposition is a tree decomposition of the same width, pw-SETH implies tw-SETH. Thus CNF-ESH alone also implies tw-SETH.

\begingroup\interlinepenalty=10000
Corollary~\ref{co:sh} relates the variable count, input length and pathwidth. Under Typical SRK-ESH, general CNF-SAT has exponential rate one, whereas 3SAT has exponential rate zero and power index one. For each fixed $\eta>0$, choosing $0<b<\eta$ keeps the reduction to 3SAT within $O(N^{1+b}\log N)=O(N^{1+\eta})$ variables without changing the source family.\par
\endgroup

Like SRK-ESH, Typical SRK-ESH has logical and structural foundations as well as algorithmic evidence. Self-reference and relative incompleteness explain how two formulas can agree on the observed clauses yet differ in satisfiability (Section~\ref{sec:evidence}). The support restriction preserves every legal companion of each retained mother. The unconditional search bounds and the analysis of known algorithms in Sections~\ref{sec:whyone} and~\ref{sec:limits} support the conjectured rate of one. This makes the family a natural benchmark for all six hypotheses. We can study why search is difficult on this family and use the reductions in Figure~\ref{fig:implications} to quantify hardness at different scales.

\section{A Density Phase Transition for Set Cover}
\label{sec:cover}

Given $s$ indexed sets $S_1,\ldots,S_s\subseteq U$ and an integer budget $k$, a feasible cover is an index set $J\subseteq[s]$ with $|J|\leq k$ and $\bigcup_{j\in J}S_j=U$. In \emph{Unique Set Cover} at most one such $J$ exists. The frequency of an element is the number of sets containing it.

Fix $0<p<1$ and require the input budget to be $k=\floor{ps}$. Any feasible cover extends to one of size $k$ by adding unused sets. Thus for decision it suffices to search $\Omega_{s,k}=\{J\subseteq[s]:|J|=k\}$. The uniqueness promise still counts covers of all sizes up to $k$. For either problem $P$ define the rate relative to this candidate space by
\[
 \widehat\gamma(P)=\inf\{c\geq0:\ P\text{ admits deterministic time }O^*(|\Omega_{s,k}|^c)\}.
\]

\begin{theorem}[Density phase transition relative to the candidate space]\label{th:cover}
Fix $0<p<1$, $D>0$ and $b\geq0$. For $|U|\leq Ds^{1+b}$ and $k=\floor{ps}$,
\begin{equation}\label{eq:relative}
 \widehat\gamma_{\rm SC}(p,b,D)=\widehat\gamma_{\rm USC}(p,b,D)=
 \begin{cases}
 0 & b=0,\\
 1 & b>0.
 \end{cases}
\end{equation}
The same holds with maximum frequency at most $\ceil{d\log s}$ for any fixed $d>0$. Only the lower bound for $b>0$ assumes Typical SRK-ESH.
\end{theorem}

\subsection{Upper bounds for Set Cover}

Testing each candidate takes polynomial time, giving the upper bound one. To compare scales, write $H_2(x)=-x\log x-(1-x)\log(1-x)$ with $0\log 0=0$. Stirling's formula gives
\begin{equation}\label{eq:choices}
 \log|\Omega_{s,k}|=\log\binom{s}{\floor{ps}}=H_2(p)s+O(\log s).
\end{equation}

When $b=0$, introduce one Boolean variable per set and one positive clause per element, on the variables of the sets containing it. An uncovered element gives an empty clause. To impose the budget, add the $s$ bits in a balanced binary tree and compare the sum with $k$. After padding to a power of two, level $j$ needs $O(js/2^j)$ gates of fan-in two. The total number of gates is $O(s)$. Encoding each gate by a constant number of clauses and one output variable gives $O(s)$ variables and $O(s)$ clauses. Lemma~\ref{le:linear} gives deterministic time $2^{o(s)}$ up to polynomial factors, regardless of the frequencies. Since $H_2(p)>0$, this is $O^*(|\Omega_{s,k}|^{o(1)})$ by~\eqref{eq:choices}.

\subsection{Encoding SAT assignments as set covers}

We use the fixed-cardinality block encoding of Cygan et al.~\cite{Cygan} and Fu, Liu and Xu~\cite{FLX}. The selection fraction determines how many bits a block can carry. After fixing the block size we choose the SAT width coefficient to control both the number of elements and their frequencies.

\begin{lemma}\label{le:covercode}
Fix integers $\ell>w\geq2$ and put $q=\floor{\log\binom{\ell}{w}}$. A CNF formula on $N$ variables with $M$ nonempty clauses of width at most $K$ has a Set Cover encoding with
\[
 g=\ceil{N/q},\qquad s=\ell g,\qquad k=wg.
\]
The number of elements is at most
\begin{equation}\label{eq:coverrows}
 g\left(\binom{\ell}{w-1}+\binom{\ell}{w}\right)+M2^{qK},
\end{equation}
and their maximum frequency is at most $\max\{\ell,(\ell-w)K\}$. Satisfying assignments correspond bijectively to feasible covers. The encoding takes polynomial time for $K=O(\log N)$.
\end{lemma}

\begin{proof}
View each of the $s$ positions as a set. Each row of the incidence matrix represents an element and lists the positions that can cover it. Partition the variables into $g$ blocks of at most $q$ bits, with $\ell$ positions per block. For each block assign its bit strings injectively to $w$-subsets of its position set $B$. Use only the actual variables of the last block, so there are no free padding bits.

For every $(w-1)$-subset $A$ of $B$, insert the row $B\setminus A$. A choice of fewer than $w$ positions lies inside some $A$ and misses that row. Hence the total budget $wg$ forces exactly $w$ choices in every block. For every unused code $W$ of size $w$ insert $B\setminus W$, excluding just that choice. Each feasible cover now determines one assignment.

For a clause meeting blocks $B_1,\ldots,B_j$, enumerate all tuples of local bit strings that falsify it. For each such tuple with codes $W_1,\ldots,W_j$, insert the row
\[
                  \bigcup_{i=1}^j(B_i\setminus W_i).
\]
With exactly $w$ choices per block, this row is missed precisely when the chosen codes agree with the tuple in every participating block. Thus the chosen positions cover all rows exactly when the assignment satisfies every clause. Each satisfying assignment gives one cover, proving the bijection.

Each clause contributes at most $2^{qj}\leq2^{qK}$ rows of length at most $(\ell-w)K$. The block rows have length at most $\ell$. These bounds give~\eqref{eq:coverrows} and the asserted running time. The first group of rows also distinguishes all positions since $w\geq2$.
\end{proof}

\subsection{Matching the fixed budget}

\begin{proof}[Proof of Theorem~\ref{th:cover}]
Fix $b,d>0$. Suppose that on the frequency-restricted family a deterministic algorithm decides Unique Set Cover in time $O^*(|\Omega_{s,k}|^{1-\delta})$ for some $0<\delta<1$. Choose a rational $c$ with
\[
 (1-\delta)H_2(p)<c<H_2(p).
\]
Equation~\eqref{eq:choices} bounds the running time by $O^*(2^{cs})$. We will preserve enough of this saving to contradict the promise version of Theorem~\ref{th:phase}.

Choose rational $\theta$ and $r$ with $0<\theta<p<r<1$ so close to $p$ that
\[
             c\,\frac{1-\theta}{1-r}<H_2(\theta).
\]
For multiples $\ell$ of the denominator of $\theta$, put $w=\theta\ell$ and $q=\floor{\log\binom{\ell}{w}}$. Since $q/\ell\to H_2(\theta)$, we may fix $\ell$ with $w\geq2$ and
\begin{equation}\label{eq:coverloss}
               \beta=c\,\frac{1-\theta}{1-r}\frac{\ell}{q}<1.
\end{equation}
Choose $\alpha>0$ so that $q\alpha<b/3$ and $(\ell-w)\alpha<d$.

Apply the promise version of Theorem~\ref{th:phase} to formulas on $N$ variables with at most $N^{1+b/3}$ clauses and width at most $\ceil{\alpha\log N}$. Reject any formula containing an empty clause directly. Lemma~\ref{le:covercode} gives $s_0=\ell\ceil{N/q}$ sets and budget $k_0=\theta s_0$. Add $t$ new elements, each covered only by its own new singleton set. With $s=s_0+t$ and $k=k_0+t$, every feasible cover uses all $t$ new sets. Deleting them recovers the original cover, so the bijection is preserved.

The required padding is
\[
 t_*=\floor{\frac{(p-\theta)s_0}{1-p}}.
\]
Indeed $0\leq p(s_0+t_*)-(k_0+t_*)<1-p$, giving $k_0+t_*=\floor{p(s_0+t_*)}$. For every integer
\begin{equation}\label{eq:padrange}
 0\leq t\leq\ceil{\frac{(r-\theta)s_0}{1-r}},
\end{equation}
including $t_*$, we have $s\leq (1-\theta)s_0/(1-r)+1$. Equation~\eqref{eq:coverrows} gives
\[
 |U|\leq O_{\ell,r}(N)+2^q N^{1+b/3+q\alpha}=o(s^{1+b}).
\]
The new elements have frequency one. The strict inequality $(\ell-w)\alpha<d$ absorbs rounding, so for large $N$ both the frequency bound and $|U|\leq Ds^{1+b}$ hold. At $t_*$ the solver therefore decides the source in time $O^*(2^{\beta N})$ by~\eqref{eq:coverloss}.

For completeness, the reduction need not compute $p$ to find $t_*$. Try every $t$ in~\eqref{eq:padrange}, keeping it fixed throughout one search for a satisfying assignment. For each successive variable ask whether setting it to zero, together with the prefix already chosen, permits a solution. Choose zero on a yes answer and one otherwise. Append unit clauses for these restrictions, keeping all $N$ variables. This preserves the promise of at most one solution, leaves $s_0$ and $t_*$ unchanged, and adds at most $N$ clauses, which does not affect the bounds above.

Stop each solver call after $2^{\ceil{\beta' N}}$ steps for a fixed rational $\beta<\beta'<1$, abandoning that trial on timeout or invalid output. This covers all promised calls for large $N$. Accept only upon verifying a complete assignment against the original formula. At $t_*$ a satisfiable input yields its unique solution. For other $t$ the solver may behave arbitrarily, but no trial can certify an unsatisfiable formula. The polynomial number of trials and calls gives a fixed saving, contradicting Theorem~\ref{th:phase}. The result extends by inclusion to general Set Cover and to inputs without the frequency bound.
\end{proof}

\subsection{Exponential rates and binary entropy}

\begin{corollary}[Fixed budget fraction]\label{co:fixed}
Under the conditions of Theorem~\ref{th:cover}, the optimal rates measured in $s$ satisfy
\begin{equation}\label{eq:coverrate}
 \gamma^{=}_{\rm SC}(p,b,D)=\gamma^{=}_{\rm USC}(p,b,D)=
 \begin{cases}
 0 & b=0,\\
 H_2(p) & b>0.
 \end{cases}
\end{equation}
\end{corollary}
\begin{proof}
For any fixed $c\geq0$, the bounds $O^*(|\Omega_{s,k}|^c)$ and $O^*(2^{cH_2(p)s})$ are equivalent by~\eqref{eq:choices}. Taking infima gives $\gamma^{=}(P)=H_2(p)\widehat\gamma(P)$. Apply Theorem~\ref{th:cover}.
\end{proof}

\begin{corollary}[Budget upper bound]\label{co:cap}
Let $0<p\leq1$ and allow any input budget $0\leq k\leq\floor{ps}$. Under the other conditions of Corollary~\ref{co:fixed}, both rates in $s$ are zero at $b=0$. For $b>0$ they are
\[
 \gamma^{\leq}_{\rm SC}(p,b,D)=\gamma^{\leq}_{\rm USC}(p,b,D)
 =\max_{0\leq x\leq p}H_2(x)=H_2(\min\{p,1/2\}).
\]
\end{corollary}
\begin{proof}
The bounded-density algorithm works for every budget. For $b>0$ the fixed fraction $x=\min\{p,1/2\}$ gives the lower bound by Corollary~\ref{co:fixed} and inclusion. On input $k$, enumerate the $k$-subsets. Their number is at most $\binom{s}{\min\{\floor{ps},\floor{s/2}\}}$, giving the matching uniform upper bound.
\end{proof}

For $p=1$ the upper bound on the budget permits every $k$, including $\floor{s/2}$. Fixing $k=s$ instead makes the decision a single union test. At $p=3/4$ and $b>0$ the two rates are $1$ for the range of budgets and $H_2(3/4)=0.811278\ldots$ for the fixed budget.

\begin{corollary}[A continuous range of rates]\label{co:spectrum}
Under Typical SRK-ESH, for fixed $b,D,d>0$ each rate $\tau\in(0,1)$ occurs at exactly two fixed fractions $p$ and $1-p$ in~\eqref{eq:coverrate}, with $0<p<1/2$. The unique maximizing fraction is $1/2$.
\end{corollary}
\begin{proof}
Binary entropy is symmetric about $1/2$ and strictly increasing on $[0,1/2]$.
\end{proof}

\subsection{Extension to unweighted Steiner Tree}

\begin{corollary}[Unweighted Steiner Tree]\label{co:steiner}
Consider unweighted graphs with $s$ nonterminals and $1\leq t\leq Ds^{1+b}$ terminals. A tree spanning the terminals may use at most $k$ nonterminals. For $k=\floor{ps}$ with $0<p<1$, let $\Omega_{s,k}$ index the $k$-subsets of nonterminals. Under the assumptions of Theorem~\ref{th:cover}, the rate relative to $\Omega_{s,k}$ is zero at $b=0$ and one at $b>0$. Measured in $s$, the rates for fixed and bounded budget fractions are those of Corollaries~\ref{co:fixed} and~\ref{co:cap}, respectively.

For every fixed $d>0$, the lower bounds already hold on bipartite graphs with terminals on one side and nonterminals on the other. One root terminal sees all nonterminals and every other terminal has degree at most $\ceil{d\log s}$.
\end{corollary}
\begin{proof}
A tree with $t$ terminals and $j$ nonterminals has $t+j-1$ edges, so the corresponding edge budget is $t+k-1$. For each $k$-subset of nonterminals, test whether all terminals lie in a single component of the graph induced by them and the selected vertices. Any feasible tree extends to such a choice by padding its nonterminal set. Conversely, a spanning tree of the component containing the terminals suffices. Unused padding vertices may be isolated. This gives the same enumeration bounds as for Set Cover. At $b=0$ the graph has $O(s)$ vertices, so the deterministic subexponential algorithm of Hajiaghayi and Mittal~\cite{HM} applies.

For $b>0$ start with Set Cover with constant $D/2$ and frequency bound $\ceil{d\log s}$. Make a nonterminal for each set and a terminal for each element, joined by incidence. Add a root terminal adjacent to every nonterminal. For large $s$, $t=|U|+1\leq Ds^{1+b}$. Every feasible tree uses sets covering all elements. Conversely, attach the chosen sets to the root and each element to one chosen set containing it. Both $s$ and $k$ are unchanged. This proves the decision lower bounds, even though a cover may yield several trees.
\end{proof}

For example, fixing $p=1/4$ gives a rate of $0.811278\ldots$ in $s$ for all three problems when $b>0$. Under Typical SRK-ESH, no deterministic algorithm saves a fixed fraction of the exponent $\log\binom{s}{\floor{s/4}}$. At $b=0$ the same number of candidates admits subexponential decision time.

\section{A Dimension Phase Transition for Orthogonal Vectors}
\label{sec:ov}

In the reductions to 3SAT and Set Cover, the clause count bounds the number of new variables and the number of elements, respectively. For Orthogonal Vectors it controls the dimension, since the split-and-list reduction assigns one coordinate to each clause. Theorem~\ref{th:phase} lets us choose the clause exponent arbitrarily close to one while retaining the promise of at most one solution. This yields the same lower dimension for OV and Unique-OV.

\subsection{From clauses to coordinates}

Let $A$ and $B$ be two indexed lists of Boolean vectors in dimension $m$, and let $q=\max\{|A|,|B|\}$. OV asks whether some pair $(u,v)\in A\times B$ satisfies $u\cdot v=0$. In \emph{Unique-OV} the number of such indexed pairs is promised to be zero or one. We allow repeated vectors and count pairs by their indices. We call a time bound $O(q^{2-\eta}m^c)$ a fixed saving for OV, with $\eta>0$ and $c\geq0$ fixed. On the polylogarithmic dimensions considered below the factor $m^c$ is $q^{o(1)}$.

In the model of Section~2.1, as in Zhou~\cite[Section 2.1]{Zhou}, a polynomial-time OV computation on the lists below uses $O(n)$-bit words. The polynomial cost per word operation is absorbed by $O^*$ at the SAT source.

\begin{lemma}[Split and list {\cite{AVW,Zhou}}]\label{le:split}
For a formula $F$ on $n$ variables with $M\ge1$ clauses of width at most $k$, one can construct two lists of sizes $2^{\floor{n/2}}$ and $2^{\ceil{n/2}}$ in dimension $M$ in $O(qM(k+1))$ literal operations. The number of indexed orthogonal pairs equals the number of satisfying assignments.
\end{lemma}
\begin{proof}
Split the variables into two sets whose sizes differ by at most one. For each assignment $x$ on the first set, let $u_x[i]=1$ if $x$ satisfies no literal of clause $i$, and set $u_x[i]=0$ otherwise. Define $v_y$ on the second set in the same way. Then
\[
 u_x\cdot v_y=\big|\{i:(x,y)\text{ falsifies clause }i\}\big|.
\]
Every full assignment occurs exactly once. Scanning the formula for each half-assignment gives the asserted cost.
\end{proof}

We can decide a formula with no clauses directly. For $M$ polynomial in $n$, a fixed saving on the resulting lists, with $0<\eta<1$, gives total time
\begin{equation}\label{eq:ovtime}
 O^*(2^{n/2})+O^*(2^{(1-\eta/2)n})
 =O^*(2^{(1-\eta/2)n}).
\end{equation}
A larger saving also implies one with $0<\eta<1$. For Unique-OV we keep the two list sizes as they are. Repeating a vector to equalize the lengths could duplicate an orthogonal pair.

\subsection{Hardness in polylogarithmic dimension}

Table~\ref{tab:ov} compares the two dimension bounds. Zhou's Theorem~3.2 and Remark~3.3~\cite{Zhou} apply Lemma~\ref{le:split} directly to the original $N$-variable promise. In our notation $a=1+\varepsilon$, so $q=2^{\ceil{N/2}}$ and $m=M_N=\Theta((\log q)^{1+a})$. We apply Lemma~\ref{le:split} to the lower-density formulas of Theorem~\ref{th:phase}. The variable count $n$ in~\eqref{eq:ovtime} now refers to an individual residual formula.

\begin{theorem}[Lower dimensions for OV and Unique-OV]\label{th:ovdim}
Under Assumption~\ref{as:typ}, for every fixed $b,D>0$, even Unique-OV admits no fixed saving on inputs with
\begin{equation}\label{eq:dim2}
 m\leq D(\log q)^{1+b}.
\end{equation}
\end{theorem}
\begin{proof}
Choose $0<b_0<b$. Consider SAT instances on $n$ variables of width at most $\ceil{\log n}$, with at most $\floor{n^{1+b_0}}$ clauses and at most one solution. By Lemma~\ref{le:split} the unpadded lists have at most one indexed orthogonal pair and
\[
 m=M\leq n^{1+b_0}\leq (2\log q)^{1+b_0}\leq D(\log q)^{1+b}
\]
for large $q$. A fixed saving for Unique-OV would give a fixed saving by~\eqref{eq:ovtime}, contradicting the promise version of Theorem~\ref{th:phase}. An algorithm for OV would also decide these inputs.
\end{proof}

\begin{table}[ht]
\centering\small
\caption{Dimension bounds excluding a fixed deterministic saving, with $x=\log q$. Both statements hold with at most one indexed orthogonal pair.}\label{tab:ov}
\renewcommand{\arraystretch}{1.2}
\begin{tabularx}{\linewidth}{@{}l l X@{}}
\toprule
Result & Dimension bound & Source hypothesis\\
\midrule
Zhou~\cite[Theorem 3.2]{Zhou} & $C_0(1+x)^{2+\varepsilon}$ & SRK-ESH\\
Theorem~\ref{th:ovdim} & $D x^{1+b}$ & Typical SRK-ESH\\
\bottomrule
\end{tabularx}
\end{table}

Zhou's coefficient $C_0$ depends on the source regime. The second row allows any fixed $D,b>0$, under the stronger assumption of Typical SRK-ESH. For $0<b<1+\varepsilon$ the ratio of the two dimension bounds grows as $(\log q)^{1+\varepsilon-b}$. Zhou maps a source input to one OV instance. Starting from the restricted promise, our density reduction can make many calls. The cost in Theorem~\ref{th:poly} includes the enumeration and every exceptional branch.

\subsection{The transition at logarithmic dimension}

For fixed $D>0$ and $b\geq0$, let $\tau_D(b)$ be the infimum of $t$ such that there exists a uniform deterministic OV algorithm running in $O(q^t m^{O(1)})$ time for $m\leq D(\log q)^{1+b}$. Denote the analogous infimum for Unique-OV by $\tau_D^{\rm u}(b)$.

\begin{theorem}[Dimension phase transition]\label{th:ovphase}
For every fixed $D>0$,
\[
 \tau_D^{\rm u}(0)\leq\tau_D(0)<2.
\]
Under Assumption~\ref{as:typ}, for every fixed $D,b>0$,
\[
 \tau_D^{\rm u}(b)=\tau_D(b)=2.
\]
\end{theorem}
\begin{proof}
Chan and Williams~\cite{CW} give a deterministic strongly subquadratic counting algorithm for Boolean orthogonality in any fixed constant times logarithmic dimension. To use the single-list formulation, append $(1,0)$ to every vector of $A$ and $(0,1)$ to every vector of $B$, then combine the lists. Each within-list pair has positive inner product and each cross-list inner product is unchanged. To distinguish repeated vectors, give each list a separate block of $\ceil{\log q}$ coordinates. Each vector carries its zero-based index in binary in its own block and zeros in the other. Cross-list products are unchanged, and the combined list has between $q$ and $2q$ distinct vectors in dimension $O_D(\log q)$. This proves the first inequality chain. For $b>0$, Theorem~\ref{th:ovdim} gives the lower bound for both problems. Testing every pair gives the upper bound $O(q^2m)$.
\end{proof}

Under Typical SRK-ESH, the optimal OV exponent therefore has the discontinuity
\[
 \lim_{b\downarrow0}\tau_D(b)=2>\tau_D(0).
\]
As in~\eqref{eq:phase}, we take the asymptotic exponent at each fixed $b$ before letting $b$ decrease to zero.

Thus, among dimension bounds $D(\log q)^\alpha$, the critical power is exactly $\alpha=1$. For $\alpha\leq1$, the algorithm at logarithmic dimension gives a fixed saving for every fixed $D>0$. For $\alpha>1$, even the promise of at most one orthogonal pair leaves the optimal exponent at two under Typical SRK-ESH.

\begin{corollary}[Moderate-dimensional OV]\label{co:mdovh}
Typical SRK-ESH implies deterministic MD-OVH~\cite[Conjecture~1.1]{ABDN}.
\end{corollary}
\begin{proof}
Suppose that for some fixed $\delta,\eta>0$ a deterministic algorithm solves OV on $Q$ vectors in dimension $\ceil{Q^\delta}$ in time $O(Q^{2-\eta})$. Convert the two lists of Theorem~\ref{th:ovphase} to a single set as in its proof. The resulting $Q$ lies between $q$ and $2q$. For any fixed $D,b>0$, the dimension is at most
\[
 D(\log q)^{1+b}+O(\log q)=o(Q^\delta).
\]
Pad each vector with zeros, supplying the extra coordinates on demand so that the padding need not be written out. This preserves orthogonality and gives a fixed saving in $q$, contradicting Theorem~\ref{th:ovphase}.
\end{proof}

\subsection{Consequences for fine-grained reductions}

Zhou~\cite[Theorem 4.1 and Proposition 4.2]{Zhou} allows a factor polynomial in the dimension in the cost of reducing OV to another problem. With~\eqref{eq:dim2} one can allow a larger factor.

\begin{corollary}\label{co:transfer}
Assume Typical SRK-ESH. Suppose a uniform deterministic reduction maps OV to a problem $Q$ with size parameter $s$. Suppose $s$, the construction time and the time to recover the OV answer from the answer to $Q$ are each bounded by
\[
 q^\gamma 2^{O(m^\theta)},\qquad
 1\leq\gamma<2,\quad 0<\theta<1.
\]
Then $Q$ has no uniform deterministic $O(s^\nu)$ algorithm for any fixed $\nu>0$ with $\gamma\nu<2$.
\end{corollary}
\begin{proof}
Choose a fixed $b>0$ satisfying $(1+b)\theta<1$. On instances of dimension at most $(\log q)^{1+b}$, the factor $2^{O(m^\theta)}$ is $q^{o(1)}$. The proposed algorithm would decide OV in time $q^{\max\{\gamma,\gamma\nu\}+o(1)}$, contradicting Theorem~\ref{th:ovdim}.
\end{proof}

For $\gamma=1$ the corollary excludes every strongly subquadratic algorithm. Substitution of Zhou's dimension into the same cost expression guarantees a subpolynomial factor only for $\theta<1/(2+\varepsilon)$.

For binary longest common subsequence, binary unit-cost edit distance and one-dimensional dynamic time warping on $\{0,1,2,4,8\}$ with absolute distance, the reductions of Bringmann and K\"unnemann~\cite{BK} have length and construction time $O(qm)$ as detailed in Zhou~\cite[Lemma 4.3]{Zhou}. At a given list size $q$, Theorem~\ref{th:ovdim} thus gives length $O(q(\log q)^{1+b})$ per call, compared with $O(q(\log q)^{2+\varepsilon})$ in the direct reduction.

For five-symbol dynamic time warping with the discrete metric, Zhou~\cite[Corollary 4.5]{Zhou} uses the $qm^{O(1)}$ reduction of Abboud, Backurs and Vassilevska Williams~\cite{ABW}. Zhou already established all four strongly subquadratic exclusions~\cite[Theorem 4.4 and Corollary 4.5]{Zhou}. The improvements concern the required OV dimension and the cost allowed in a further reduction.

\section{Why Study Extreme Hardness?}
\label{sec:discussion}

\paragraph{Degrees of hardness within NP-completeness.}
A polynomial-time algorithm for 3SAT would give one for SAT. Why does the same argument fail for the subexponential algorithm now available for 3SAT~\cite{OAI}? Even a reduction from $n$ variables to $m=\ceil{n\log n}$ variables would turn a time bound of $2^{m/\log m}$ into $2^{(1+o(1))n}$. Polynomial-time reductions can conceal a difference as large as the gap between subexponential and nearly exhaustive search.

For SAT families with polynomial input length in the variable count $n$, call polynomial-time problems \emph{easy} and problems admitting a subexponential algorithm but no polynomial-time algorithm \emph{moderately hard}. At the other end of the scale, \emph{extreme hardness} means that no fixed proportional saving in the exponent of $2^n$ is possible~\cite{XZ}.

\paragraph{Are moderately hard problems closer to easy problems?}
In terms of exponential rates, the answer is yes. Consider three running times on the same scale, a polynomial $T_{\rm easy}$, a superpolynomial $T_{\rm moderate}=2^{o(n)}$ and $T_{\rm extreme}=2^{n-o(n)}$. On a logarithmic scale their gaps satisfy
\[
 \frac{\log T_{\rm moderate}(n)-\log T_{\rm easy}(n)}
      {\log T_{\rm extreme}(n)-\log T_{\rm moderate}(n)}
 \longrightarrow 0.
\]
Thus, on a logarithmic scale, the distance from moderate hardness to polynomial time is asymptotically negligible compared with the distance to exhaustive search. In measuring computational difficulty, the exponential rate $\gamma$ takes priority over the power index $\beta$. All positive exponential rates give $\beta=1$, whereas at rate zero the power index can still distinguish degrees of difficulty.

\begin{center}
\begin{tabular}{@{}lcc@{}}
\toprule
Problem & Exponential rate $\gamma$ & Power index $\beta$\\
\midrule
2SAT & 0 & 0\\
3SAT & 0 & 1\\
SAT of logarithmic width with at most $Dn^{1+b}$ clauses & 1 & 1\\
\bottomrule
\end{tabular}
\end{center}

The last row uses width at most $\ceil{d\log n}$ for fixed $d,D,b>0$. The zeros are unconditional. The ones follow under Typical SRK-ESH from~\eqref{eq:indices} and Theorem~\ref{th:phase}. In terms of exponential rates, 3SAT is as close to 2SAT as possible. Both have rate zero. Under Typical SRK-ESH, their power indices distinguish them sharply. The power index of 2SAT is zero, whereas that of 3SAT is one, the largest possible value for SAT.

\paragraph{A perspective on P versus NP.}
A superpolynomial lower bound for any NP-complete problem would separate P from NP. But are all NP-complete problems equally revealing about the sources of computational hardness? If we do not understand what makes a problem hard, how can we hope to prove that it is hard? The long-standing difficulty of separating P from NP may stem in part from seeking an explanation of computational hardness in moderately hard problems such as 3SAT, which are much closer to easy problems than to extremely hard ones in terms of exponential rates.

\emph{The most revealing instances of computational hardness may be found where hardness is most extreme.} When even a fixed proportional saving in the exponent appears out of reach, we can ask a concrete question. What feature of the problem could force an algorithm to do nearly as much work as exhaustive search? Identifying such a feature would tell us what a lower-bound proof needs to explain.

\paragraph{\texorpdfstring{{\boldmath$\mathrm{P}\ne\mathrm{NP}$}}{P ≠ NP} as a hardness hypothesis.}
We usually regard $\mathrm{P}\ne\mathrm{NP}$ as a conjecture to be proved. Suppose instead that we take it as a hypothesis. What does it tell us about the difficulty of solving NP-complete problems? It rules out polynomial-time algorithms but leaves open the possibility of algorithms running in time $n^{\log\log\log n}$, or even $n^{f(n)}$ for some arbitrarily slowly growing unbounded function $f$, where $n$ denotes the input length. Clearly, knowing that $\mathrm{P}\ne\mathrm{NP}$ alone tells us very little about how hard a problem actually is. This limitation has motivated the introduction of stronger hypotheses, including ETH and SETH~\cite{IP}, and numerous hypotheses in fine-grained complexity~\cite{VW}.

The variety of these hypotheses raises a question. What should we ask of a hardness hypothesis? For the quantitative lower bounds sought here, $\mathrm{P}\ne\mathrm{NP}$ is too weak, while ETH and SETH proved too strong. Formulating hypotheses is a fundamental task of scientific inquiry. We must also test them in practice and revise them when the facts contradict their predictions. Li's account of the revision of scientific theories~\cite[pp.~161--233]{Li} provides a framework for this process. In complexity theory, a new algorithm can supply precisely such a test. The subexponential SAT algorithm for every fixed clause width~\cite{OAI} refutes both ETH and SETH.

A hypothesis that identifies a common source of hardness might explain why many problems are hard and yield precise lower bounds for them at different scales. We might then need fewer separate assumptions. The breadth and precision of the consequences offer one way to assess the explanatory power of a proposed source of hardness.

There is a simple reason to look more closely at verification. For a problem in NP, a short certificate for a yes-instance can be checked in polynomial time. Every problem in P shares this property. Ease of verification alone therefore tells us little about what makes a problem hard. In SAT, checking a proposed assignment is easy at every clause width. Which changes in the structure of a formula could make finding a satisfying assignment so difficult?

\paragraph{Extreme hardness as a starting point.}
The choice of a problem and the choice of a hypothesis come together in self-referential $K$-SAT. Which features of this family help us understand its conjectured hardness, and how much can they tell us about other problems?

A single clause can eliminate the unique solution while leaving every variable support unchanged. How long can a search proceed before it detects the effect of that change? On typical random companions, at every fixed fractional depth, nearly the full exponent of the partial assignment count survives direct conflict checks. Along the unique solution of the mother, direct unit implications leave almost all bits to guess. These results identify specific limits of local inference. Whether an unrestricted algorithm can combine information from many clauses to save a fixed fraction of the exponent remains open.

A partial assignment can falsify only clauses supported entirely on the assigned variables. Counting such clauses helps explain the abundance of surviving branches. Averaging related counts over enlarged variable sets gives the weights in Section~\ref{sec:weights} that control how many clauses remain after restriction. The search analysis uses additional properties of random formulas. The reduction needs only the uniform support bound, so the same observation guides a worst-case argument.

The reduction to 3SAT illustrates what we gain by starting at the extreme. For every fixed $\eta>0$, we can choose the density exponent $b>0$ small enough to encode the hard $N$-variable formulas of Theorem~\ref{th:phase} as 3CNFs on $m=O(N^{1+\eta})$ variables. For any proposed $2^{O(m^{1-\varepsilon})}$ bound with $0<\varepsilon<1$, choosing $\eta$ so that $(1+\eta)(1-\varepsilon)<1$ would give a subexponential algorithm for those formulas. Thus, under Typical SRK-ESH, the freedom to approach the critical density fixes the power index of 3SAT at one even though its exponential rate is zero.

The same hypothesis yields quantitative bounds for 3SAT in primal pathwidth, Set Cover, Steiner Tree and Orthogonal Vectors. The clause bound that limits the number of variables introduced in the reduction to 3SAT also limits the universe size in Set Cover and the dimension in Orthogonal Vectors. The diversity of these consequences suggests that different forms of computational hardness may share a common structural origin.

\section{Conclusions}
\label{sec:conclusion}

At logarithmic width, the optimal exponential rate of SAT jumps from zero for a linear clause budget to one for $Dn^{1+b}$ clauses under Typical SRK-ESH. A single source family gives this transition for every fixed $D,b>0$, even when at most one solution is promised. Theorem~\ref{th:quant} quantifies how much hardness the reduction transfers even if the source rate falls below one.

The critical power is one for the clause count in SAT, the universe size in Set Cover and the dimension in Orthogonal Vectors, measured respectively against $n$, $s$ and $\log q$. At power one, SAT and Set Cover admit subexponential algorithms and OV admits a strongly subquadratic algorithm. At every fixed power above one, Typical SRK-ESH makes exhaustive search optimal in the exponent for all three problems. For Set Cover and unweighted Steiner Tree, the candidate count $\binom{s}{\floor{ps}}$ explains why the optimal rate in $s$ depends on the budget through $H_2(p)$.

For 3SAT the choice of parameter matters even at bounded occurrence. Under Typical SRK-ESH, the exponential rate is zero in the variable count but reaches one in primal pathwidth. The same hypothesis yields the six SAT hypotheses in Figure~\ref{fig:implications}, as well as tw-SETH and deterministic MD-OVH. Our answer to Lampis's question is unconditional. Restricting each variable to three occurrences preserves every fixed exponential base in primal pathwidth.

Fu, Liu and Xu~\cite[Section~9]{FLX} interpret the hardness of self-referential families as a projection of G\"odelian incompleteness onto finite computation. Our findings lend further support to this view. Identifying a computational limit, explaining its structural origin and using it to measure the difficulty of other problems are closely connected tasks. The same structure that helps explain the limits of local inference also guides the quantitative transfer of hardness, bringing \emph{why a problem is hard} and \emph{how hard it is} within a common mathematical framework. This leads to a central question for future research: \emph{To what extent can different forms of computational hardness be understood as manifestations of a common logical obstruction?}

\section*{Use of Artificial Intelligence}
\phantomsection\addcontentsline{toc}{section}{Use of Artificial Intelligence}
OpenAI's ChatGPT assisted the authors in developing mathematical arguments, drafting proofs, checking intermediate calculations, and revising the manuscript. The authors are responsible for the results and the final text.

\phantomsection
\clearpage
\appendix
\section{Uniquely Satisfiable 2CNFs of Prescribed Pathwidth}\label{app:pw}

We prove Lemma~\ref{le:exactpw}. Put $W=P-1$. We construct a graph on $O(W\log(W+1))$ vertices with $W$ input and $W$ output terminals. A fixed routing will force a unique solution, while the freedom to route any permutation in the underlying graph will certify the minimum width.

\subsection{A rearrangeable network}

We use the recursive switching principle of Bene\v{s}~\cite{Benes}, spelling out the construction for arbitrary $W$. A switch is a $K_{2,2}$ with inputs $u_1,u_2$ and outputs $v_1,v_2$. Either matching routes two paths without a shared vertex. Ports of different switches are distinct and a wire is an edge between ports. Each port has one external wire. At each end of each of the $W$ lines place a separate triangle with a designated terminal vertex for its wire.

For $W=1$ join the terminals by a wire. For $W=2$ use one switch. For $W\ge3$ pair consecutive inputs and use one switch per pair, sending one output to each of two subnetworks of sizes $\ceil{W/2}$ and $\floor{W/2}$. Use the reverse arrangement at the output end. An unpaired input and an unpaired output use the larger subnetwork. Only the outermost ends carry triangles. A subnetwork of size one simply continues its wire. Each recursion level uses $O(W)$ switches and the depth is $O(\log(W+1))$.

\begin{figure}[htbp]
\centering
\setlength{\unitlength}{1pt}
\begin{picture}(376,96)
\qbezier(6,92)(6.0,84.0)(6,76)
\qbezier(6,92)(13.0,88.0)(20,84)
\qbezier(6,76)(13.0,80.0)(20,84)
\qbezier(370,92)(370.0,84.0)(370,76)
\qbezier(370,92)(363.0,88.0)(356,84)
\qbezier(370,76)(363.0,80.0)(356,84)
\qbezier(20,84)(36.0,84.0)(52,84)
\qbezier(324,84)(340.0,84.0)(356,84)
\qbezier(6,68)(6.0,60.0)(6,52)
\qbezier(6,68)(13.0,64.0)(20,60)
\qbezier(6,52)(13.0,56.0)(20,60)
\qbezier(370,68)(370.0,60.0)(370,52)
\qbezier(370,68)(363.0,64.0)(356,60)
\qbezier(370,52)(363.0,56.0)(356,60)
\qbezier(20,60)(36.0,60.0)(52,60)
\qbezier(324,60)(340.0,60.0)(356,60)
\qbezier(6,44)(6.0,36.0)(6,28)
\qbezier(6,44)(13.0,40.0)(20,36)
\qbezier(6,28)(13.0,32.0)(20,36)
\qbezier(370,44)(370.0,36.0)(370,28)
\qbezier(370,44)(363.0,40.0)(356,36)
\qbezier(370,28)(363.0,32.0)(356,36)
\qbezier(20,36)(36.0,36.0)(52,36)
\qbezier(324,36)(340.0,36.0)(356,36)
\qbezier(6,20)(6.0,12.0)(6,4)
\qbezier(6,20)(13.0,16.0)(20,12)
\qbezier(6,4)(13.0,8.0)(20,12)
\qbezier(370,20)(370.0,12.0)(370,4)
\qbezier(370,20)(363.0,16.0)(356,12)
\qbezier(370,4)(363.0,8.0)(356,12)
\qbezier(20,12)(36.0,12.0)(52,12)
\qbezier(324,12)(340.0,12.0)(356,12)
\qbezier(52,84)(70.0,84.0)(88,84)
\qbezier(52,84)(70.0,72.0)(88,60)
\qbezier(52,60)(70.0,60.0)(88,60)
\qbezier(52,60)(70.0,72.0)(88,84)
\qbezier(52,36)(70.0,36.0)(88,36)
\qbezier(52,36)(70.0,24.0)(88,12)
\qbezier(52,12)(70.0,12.0)(88,12)
\qbezier(52,12)(70.0,24.0)(88,36)
\qbezier(170,84)(188.0,84.0)(206,84)
\qbezier(170,84)(188.0,72.0)(206,60)
\qbezier(170,60)(188.0,60.0)(206,60)
\qbezier(170,60)(188.0,72.0)(206,84)
\qbezier(170,36)(188.0,36.0)(206,36)
\qbezier(170,36)(188.0,24.0)(206,12)
\qbezier(170,12)(188.0,12.0)(206,12)
\qbezier(170,12)(188.0,24.0)(206,36)
\qbezier(288,84)(306.0,84.0)(324,84)
\qbezier(288,84)(306.0,72.0)(324,60)
\qbezier(288,60)(306.0,60.0)(324,60)
\qbezier(288,60)(306.0,72.0)(324,84)
\qbezier(288,36)(306.0,36.0)(324,36)
\qbezier(288,36)(306.0,24.0)(324,12)
\qbezier(288,12)(306.0,12.0)(324,12)
\qbezier(288,12)(306.0,24.0)(324,36)
\qbezier(88,84)(129.0,84.0)(170,84)
\qbezier(88,60)(129.0,48.0)(170,36)
\qbezier(88,36)(129.0,48.0)(170,60)
\qbezier(88,12)(129.0,12.0)(170,12)
\qbezier(206,84)(247.0,84.0)(288,84)
\qbezier(206,60)(247.0,48.0)(288,36)
\qbezier(206,36)(247.0,48.0)(288,60)
\qbezier(206,12)(247.0,12.0)(288,12)
\color{ink}
\put(6,4){\circle*{4}}
\put(6,20){\circle*{4}}
\put(6,28){\circle*{4}}
\put(6,44){\circle*{4}}
\put(6,52){\circle*{4}}
\put(6,68){\circle*{4}}
\put(6,76){\circle*{4}}
\put(6,92){\circle*{4}}
\put(20,12){\circle*{4}}
\put(20,36){\circle*{4}}
\put(20,60){\circle*{4}}
\put(20,84){\circle*{4}}
\put(52,12){\circle*{4}}
\put(52,36){\circle*{4}}
\put(52,60){\circle*{4}}
\put(52,84){\circle*{4}}
\put(88,12){\circle*{4}}
\put(88,36){\circle*{4}}
\put(88,60){\circle*{4}}
\put(88,84){\circle*{4}}
\put(170,12){\circle*{4}}
\put(170,36){\circle*{4}}
\put(170,60){\circle*{4}}
\put(170,84){\circle*{4}}
\put(206,12){\circle*{4}}
\put(206,36){\circle*{4}}
\put(206,60){\circle*{4}}
\put(206,84){\circle*{4}}
\put(288,12){\circle*{4}}
\put(288,36){\circle*{4}}
\put(288,60){\circle*{4}}
\put(288,84){\circle*{4}}
\put(324,12){\circle*{4}}
\put(324,36){\circle*{4}}
\put(324,60){\circle*{4}}
\put(324,84){\circle*{4}}
\put(356,12){\circle*{4}}
\put(356,36){\circle*{4}}
\put(356,60){\circle*{4}}
\put(356,84){\circle*{4}}
\put(370,4){\circle*{4}}
\put(370,20){\circle*{4}}
\put(370,28){\circle*{4}}
\put(370,44){\circle*{4}}
\put(370,52){\circle*{4}}
\put(370,68){\circle*{4}}
\put(370,76){\circle*{4}}
\put(370,92){\circle*{4}}
\end{picture}
\caption{Four lines and six switches. Dots denote distinct vertices. Crossings of wires are not vertices. Each end triangle meets the network at one terminal.}\label{fig:network}
\end{figure}
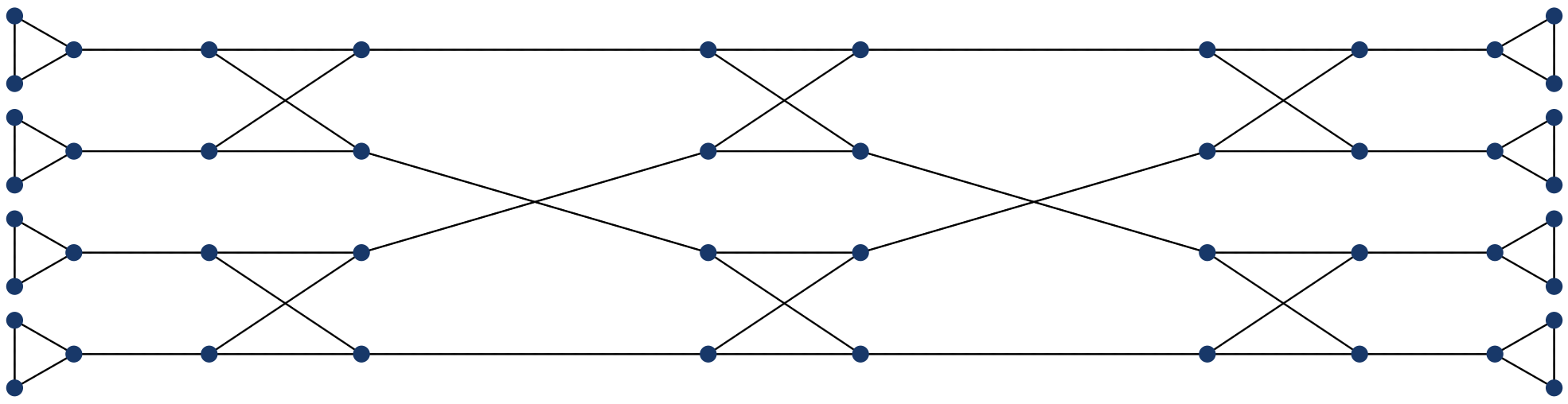

For any permutation, form a bipartite multigraph on the input and output groups, with an edge for each input and its prescribed output. All degrees are two except for the two singletons when $W$ is odd. The components are even cycles (including parallel pairs) and, in the odd case, one path of odd length since its ends are on opposite sides. Color edges alternately red and blue, starting the path with red so it ends with red as well. Each pair has one edge of each color and both singletons have red edges. The colors therefore prescribe permutations in the larger and smaller subnetworks, respectively. Induction routes them on vertex-disjoint paths. The end switches realize the required matchings, completing the routing. These paths use no triangle vertices other than their own terminals.

\subsection{A uniquely satisfiable encoding}

Use one Boolean variable per vertex. On each triangle with terminal $b$ and other vertices $a,c$, impose $a\to b\to c\to a$. Add $(a\lor c)$ on each input triangle. The cycle makes the three values equal, so every input is true. The extra clause uses an existing edge. Orient each wire from input toward output and encode it by the corresponding implication. On each switch impose
\[
 (\neg u_1\lor v_1)\land(\neg u_2\lor v_2)
 \land(u_1\lor v_2)\land(u_2\lor v_1).
\]
The two implications propagate truth along the straight matching. Following the wires forces every switch output and then every output triangle to be true. The all-true assignment satisfies every clause and is thus unique. Each port occurs in two switch clauses and one wire clause. Each triangle vertex occurs in two cycle clauses and at most one other clause. All clauses are binary on distinct variables, and their primal graph is exactly the graph constructed above.

\subsection{Exact pathwidth}

For the upper bound maintain one current vertex on each active line. Introduce the input triangles one at a time, retaining only their terminals. Traverse a wire by introducing the next port before forgetting its predecessor. At a switch keep both input ports while introducing both outputs, then forget both inputs. Process the two subnetworks in succession, retaining the current ports on all lines of the idle subnetwork. In a subnetwork of size $w$ the local maximum is $w+2$ by induction, with $W-w$ other current vertices. Finally transfer each line to its output terminal, forget the preceding port, introduce the two remaining triangle vertices and forget the triangle. Each edge is covered and every vertex remains present from its introduction to its last use. The largest bag has size at most $W+2$.

For the converse, take any path decomposition $(B_1,\ldots,B_q)$. The three vertex intervals of a triangle intersect pairwise and therefore have a common index. Choose one such index for each triangle and order the triangles $T_1,\ldots,T_{2W}$ so their indices satisfy $t_1\le\cdots\le t_{2W}$, breaking ties arbitrarily. Color the first $W$ triangles red and the rest blue. If $r$ inputs are red, exactly $r$ outputs are blue. Match the red inputs to the blue outputs and the remaining inputs to the red outputs. This permutation yields $W$ vertex-disjoint paths between opposite colors.

Discard the path incident with $T_W$. Each remaining path avoids $T_W$ and has endpoints in triangles with chosen indices on opposite sides of $j=t_W$, allowing equality. The union of the vertex intervals along a path is an interval, since consecutive vertices share a bag. Hence every remaining path meets $B_j$. The $W-1$ paths contribute distinct vertices outside $T_W$, while $T_W$ contributes three more. Hence $|B_j|\ge W+2$ and the minimum width is $W+1=P$. Both the formula and its optimal decomposition can be constructed in time polynomial in $P$.\hfill$\square$

\addcontentsline{toc}{section}{References}
\begin{thebibliography}{MIT$^{+}$26}
\normalsize
\setlength{\itemsep}{4pt}\setlength{\parsep}{0pt}\setlength{\parskip}{0pt}
\urlstyle{same}
\renewcommand{\doi}[1]{\href{https://doi.org/#1}{doi:\nolinkurl{#1}}}
\bibitem[ABW15]{ABW}
A. Abboud, A. Backurs and V. Vassilevska Williams.
Tight hardness results for LCS and other sequence similarity measures.
In \emph{Proceedings of the 56th Annual IEEE Symposium on Foundations of Computer Science}, pp.~59--78, 2015.
\doi{10.1109/FOCS.2015.14}.

\bibitem[ABD$^{+}$18]{ABDN}
A. Abboud, K. Bringmann, H. Dell and J. Nederlof.
More consequences of falsifying SETH and the orthogonal vectors conjecture.
In \emph{Proceedings of the 50th Annual ACM SIGACT Symposium on Theory of Computing}, 2018.
\doi{10.1145/3188745.3188938}.

\bibitem[AVW21]{AVW}
A. Abboud and V. Vassilevska Williams.
Fine-grained hardness for edit distance to a fixed sequence.
In \emph{48th International Colloquium on Automata, Languages, and Programming (ICALP 2021)}, LIPIcs 198, pp.~7:1--7:14, 2021.
\doi{10.4230/LIPIcs.ICALP.2021.7}.

\bibitem[AS08]{AS}
N. Alon and J. H. Spencer.
\emph{The Probabilistic Method}, third edition.
Wiley, 2008.

\bibitem[Ben64]{Benes}
V. E. Bene\v{s}.
Optimal rearrangeable multistage connecting networks.
\emph{Bell System Technical Journal}, 43:1641--1656, 1964.
\doi{10.1002/j.1538-7305.1964.tb04103.x}.

\bibitem[BK15]{BK}
K. Bringmann and M. K\"unnemann.
Quadratic conditional lower bounds for string problems and dynamic time warping.
In \emph{Proceedings of the 56th Annual IEEE Symposium on Foundations of Computer Science}, pp.~79--97, 2015.
\doi{10.1109/FOCS.2015.15}.

\bibitem[CIP06]{CIP}
C. Calabro, R. Impagliazzo and R. Paturi.
A duality between clause width and clause density for SAT.
In \emph{Proceedings of the 21st Annual IEEE Conference on Computational Complexity}, pp.~252--260, 2006.
\doi{10.1109/CCC.2006.6}.

\bibitem[CW21]{CW}
T. M. Chan and R. Williams.
Deterministic APSP, Orthogonal Vectors, and more: Quickly derandomizing Razborov--Smolensky.
\emph{ACM Transactions on Algorithms}, 17(1), 2021.
\doi{10.1145/3402926}.

\bibitem[CLY26]{CLY}
B. Cui, S. C. Liu and Y. Yu.
Improved deterministic algorithms for $k$-SAT: Generalization of chains and recurrence proof.
\arx{2611.16814}, 2026.

\bibitem[CMZ26]{CMZ}
L. Chen, Y. Mao and G. Zhang.
Refuting the Set Cover Conjecture via Decision Sparsification.
\arx{2612.05587}, 2026.

\bibitem[CDL$^{+}$16]{Cygan}
M. Cygan, H. Dell, D. Lokshtanov, D. Marx, J. Nederlof, Y. Okamoto, R. Paturi, S. Saurabh and M. Wahlstr\"om.
On problems as hard as CNF-SAT.
\emph{ACM Transactions on Algorithms}, 12(3), Article 41, 2016.
\doi{10.1145/2925416}.

\bibitem[DW05]{DW}
E. Dantsin and A. Wolpert.
Derandomization of Schuler's algorithm for SAT.
In \emph{Theory and Applications of Satisfiability Testing}, LNCS 3542, pp.~80--88. Springer, 2005.
\doi{10.1007/11527695_7}.

\bibitem[FLL$^{+}$26]{FLL}
W. Fang, X. Li, J. Liu, J. Luo, Y. Tong and K. Xu.
Self-Referential $K$-SAT and the Finite Analogue of G\"odel's Incompleteness Theorem.
\arx{2607.01671v3}, 2026.

\bibitem[FLX26]{FLX}
Z. Fu, T. Liu and K. Xu.
Some Problems Are Relative-Incomplete and as Hard as Self-Referential $K$-SAT.
\arx{2612.26054}, 2026.

\bibitem[HM26]{HM}
M. Hajiaghayi and D. Mittal.
Weighted Steiner Tree in Subexponential Time.
\arx{2612.02338v2}, 2026.

\bibitem[IP01]{IP}
R. Impagliazzo and R. Paturi.
On the complexity of $k$-SAT.
\emph{Journal of Computer and System Sciences}, 62(2):367--375, 2001.
\doi{10.1006/jcss.2000.1727}.

\bibitem[IPZ01]{IPZ}
R. Impagliazzo, R. Paturi and F. Zane.
Which problems have strongly exponential complexity?
\emph{Journal of Computer and System Sciences}, 63(4):512--530, 2001.
\doi{10.1006/jcss.2001.1774}.

\bibitem[Kar72]{Karp}
R. M. Karp.
Reducibility among combinatorial problems.
In \emph{Complexity of Computer Computations}, pp.~85--103. Plenum Press, 1972.
\doi{10.1007/978-1-4684-2001-2_9}.

\bibitem[Lam25a]{Lampis}
M. Lampis.
The primal pathwidth SETH.
In \emph{Proceedings of the 2025 Annual ACM-SIAM Symposium on Discrete Algorithms}, 2025.
\doi{10.1137/1.9781611978322.47}. Full version, \arx{2403.07239}.

\bibitem[Lam25b]{LamTree}
M. Lampis.
$k$-SUM hardness implies treewidth-SETH.
\arx{2510.08185}, 2025.

\bibitem[LV26]{LV}
M. Lampis and M. Vasilakis.
The primal pathwidth ETH.
\arx{2612.30809}, 2026.

\bibitem[Li14]{Li}
W. Li.
\emph{Mathematical Logic: Foundations for Information Science}.
2nd edition, Progress in Computer Science and Applied Logic, vol.~25.
Birkh\"auser, Basel, 2014.
\doi{10.1007/978-3-0348-0862-0}.

\bibitem[Liu18]{Liu}
S. Liu.
Chain, generalization of covering code, and deterministic algorithm for $k$-SAT.
In \emph{45th International Colloquium on Automata, Languages, and Programming}, LIPIcs 107, Article 88, 2018.
\doi{10.4230/LIPIcs.ICALP.2018.88}.

\bibitem[LX26]{LX}
J. Luo and K. Xu.
Self-Reference and Relative Incompleteness: From Logical Obstructions to Hardness Hypotheses.
\arx{2611.32095}, 2026.

\bibitem[MIT$^{+}$26]{MIT}
MIT Hardness Group, J. Brunner, E. D. Demaine, F. Frei, T. Gomez, M. Hecher, J. Li and J. Lynch.
ETH is Dead, Long Live SH.
\arx{2611.02650v2}, 2026.

\bibitem[OAI26]{OAI}
OpenAI.
\href{https://github.com/openai/math/tree/main/preprints/The-Exponential-Time-Hypothesis-is-False-October-25-2026}{The Exponential Time Hypothesis is False}.
OpenAI Math Release, October 25, 2026.

\bibitem[PPS$^{+}$05]{PPSZ}
R. Paturi, P. Pudl\'ak, M. E. Saks and F. Zane.
An improved exponential-time algorithm for $k$-SAT.
\emph{Journal of the ACM}, 52(3):337--364, 2005.
\doi{10.1145/1066100.1066101}.

\bibitem[Sch24]{Scheder}
D. Scheder.
PPSZ is better than you think.
\emph{TheoretiCS} 3 (2024), Article 5, pp.~1--37.
\doi{10.46298/theoretics.24.5}.

\bibitem[SH90]{SH}
R. E. Stearns and H. B. Hunt III.
Power indices and easier hard problems.
\emph{Mathematical Systems Theory}, 23:209--225, 1990.
\doi{10.1007/BF02090776}.

\bibitem[Tov84]{Tov}
C. A. Tovey.
A simplified NP-complete satisfiability problem.
\emph{Discrete Applied Mathematics}, 8(1):85--89, 1984.
\doi{10.1016/0166-218X(84)90081-7}.

\bibitem[VW18]{VW}
V. Vassilevska Williams.
On some fine-grained questions in algorithms and complexity.
In \emph{Proceedings of the International Congress of Mathematicians, Rio de Janeiro 2018}, Vol.~IV, pp.~3447--3487. World Scientific, 2018.
\doi{10.1142/9789813272880_0188}.

\bibitem[XZ25]{XZ}
K. Xu and G. Zhou.
SAT requires exhaustive search.
\emph{Frontiers of Computer Science}, 19:1912405, 2025.
\doi{10.1007/s11704-025-50231-4}.

\bibitem[Zha26]{Zhao}
C. Zhao.
Solution-space geometry of logarithmic-width $K$-SAT and self-referential hardness.
\arx{2611.35985}, 2026.

\bibitem[Zho26]{Zhou}
G. Zhou.
Quadratic-Time Barriers from Self-Referential SAT.
\arx{2611.07308v1}, 2026.
\end{thebibliography}
\end{document}